\documentclass[letterpaper,twocolumn,10pt]{article}
\usepackage{usenix2019_v3}

\usepackage{xspace}
\usepackage{enumitem}
\usepackage[svgnames,table]{xcolor}
\usepackage{xurl}
\usepackage{comment}

\usepackage{graphicx}
\graphicspath{{figures/}}
\usepackage{float}
\usepackage{booktabs}
\usepackage{makecell}
\usepackage{colortbl}
\usepackage{tabularx}
\usepackage{subcaption}
\usepackage{tcolorbox}
\usepackage{amsmath,amsfonts,amssymb}
\usepackage[ruled,linesnumbered]{algorithm2e}

\usepackage{tikz}
\usetikzlibrary{arrows.meta,positioning,calc}

\definecolor{uColor}{HTML}{1565C0}
\definecolor{vColor}{HTML}{107C41}
\definecolor{rColor}{HTML}{A94B14}
\definecolor{rFill}{HTML}{EEDBD0}
\definecolor{latColor}{HTML}{B02A37}
\definecolor{latFill}{HTML}{FBEAEA}
\definecolor{uFill}{HTML}{D5E3F4}
\definecolor{vFill}{HTML}{D4E7DD}

\tikzset{
    scmvar/.style={
        rectangle, draw=black, line width=0.4pt, fill=white,
        inner sep=2pt, minimum width=27pt, minimum height=13pt
    },
    varu/.style={scmvar, draw=uColor, fill=uFill},
    varv/.style={scmvar, draw=vColor, fill=vFill},
    varr/.style={scmvar, draw=rColor, fill=rFill},
    latent/.style={draw=latColor, fill=latFill,
                   dash pattern=on 2.2pt off 1.8pt},
    scmedge/.style={
        -{Triangle[length=3.8pt, width=3.3pt]},
        draw=black, line width=0.45pt
    },
    podu/.style={draw=uColor, line width=0.6pt, rounded corners=6pt},
    podv/.style={draw=vColor, line width=0.6pt, rounded corners=6pt},
    svcu/.style={draw=uColor, line width=0.5pt, rounded corners=2pt,
                 dash pattern=on 2.2pt off 1.8pt},
    svcv/.style={draw=vColor, line width=0.5pt, rounded corners=2pt,
                 dash pattern=on 2.2pt off 1.8pt},
    grpu/.style={draw=uColor!55, line width=0.45pt, rounded corners=3pt},
    tagu/.style={inner sep=1.2pt, font=\small, text=uColor},
    tagv/.style={inner sep=1.2pt, font=\small, text=vColor},
    alabel/.style={inner sep=1.4pt, font=\small},
    podsq/.style={rectangle, rounded corners=4pt, line width=0.6pt,
                  inner sep=1pt, minimum width=20pt, minimum height=15pt},
    policy/.style={circle, line width=0.6pt, inner sep=1pt, minimum size=19pt},
    cnum/.style={circle, draw=black, line width=0.35pt, fill=white,
                 inner sep=0.5pt, minimum size=8pt, font=\tiny},
    span/.style={rectangle, line width=0.5pt, minimum height=7pt},
    guide/.style={draw=gray, line width=0.4pt,
                  dash pattern=on 1.1pt off 1.5pt},
}

\definecolor{stepblue}{HTML}{142544}
\newcommand{\stepcircle}[1]{%
  \tikz[baseline=(n.base)]{
    \node[circle, fill=stepblue, text=white,
          font=\sffamily\footnotesize, inner sep=0pt,
          minimum size=0.8em] (n) {#1};
  }%
}

\newcommand{\para}[1]{\smallskip\noindent\textbf{#1}~}

\newcommand{\sysname}{Mallorn\xspace}
\newcommand{\bench}{DorBench\xspace}

\usepackage{titling}
\begin{document}

\title{\Large \bf \sysname: Scale-Invariant Causal Performance Modeling of Cloud Microservices}

\author{
  Han-Ting Liang$^{*}$,
  Yinjie Zhao$^{*}$,
  Ang Li,
  Anya Gill,\\[2pt]
  Chieh-Jan Mike Liang$^{\dagger}$,
  Indranil Gupta,
  Francis Y. Yan\\[4pt]
  \textit{University of Illinois Urbana-Champaign,
  $^{\dagger}$Microsoft Research}
}
\date{}

\maketitle

\renewcommand{\thefootnote}{\fnsymbol{footnote}}
\footnotetext[1]{Equal contribution.}
\renewcommand{\thefootnote}{\arabic{footnote}}

\begin{abstract}
Operating cloud microservices 
requires predicting how system interventions
(e.g., scaling replicas or rerouting traffic)
would affect end-to-end latency before actually deploying them.
Existing learning-based predictors
rely on observational correlations that break down
under such interventions, while prior causal methods
struggle to generalize across deployment scales.
We present \textit{\sysname}, a scale-invariant causal performance
prediction framework for microservices that combines
causal inference with learning.
\sysname{} {\it extracts and composes}:
it (1)~extracts %
local
causal mechanisms among each service instance's workload,
configuration, resource state, and latency,
and (2)~composes them to estimate
causal effects on service-level and end-to-end metrics.
This design makes the learned
mechanisms reusable across deployments,
enabling \sysname to train on data
collected in small-scale staging environments---where
interventional experiments are practical---and
transfer directly to large-scale production clusters.
To evaluate \sysname, we construct a benchmark
for interventional performance prediction.
It features a 3.76~TB dataset collected
from 30,038 controlled experiments
across staging (200~vCPUs) and
production-scale (2,200~vCPUs) Kubernetes deployments.
When trained in staging and tested in the production-scale cluster,
\sysname reduces P95 latency prediction error by
28.1\%--53.2\% compared with baselines.
\end{abstract}

\section{Introduction}
\label{sec:intro}

Cloud operators routinely face high-stakes
\textit{what-if} questions when managing microservice
deployments: what would happen to the end-to-end latency 
if incoming traffic doubled?
Or if a service's replica count increased? 
Or if its CPU usage changed?
Answering 
these questions \textit{before} applying changes
production
is essential to prevent service-level objective (SLO) violations
during operational tasks such as capacity planning and
incident mitigation.
More broadly, this predictive capability can both assist human operators and provide a pre-deployment guardrail, e.g.,
when LLM agents are %
entrusted to manage cloud systems~\cite{rca-llm-eurosys,llm-rca-agents,confucius,stratus}.

Existing learning-based performance predictors for
microservices~\cite{zhang2021sinan,graf}
cannot reliably answer what-if questions
because they rely on observational correlations that break down
under hypothetical \textit{interventions}.
For example, low CPU usage is often observed alongside
low latency under light workload.
However, this {\it correlation} does not imply the {\it causation} that reducing CPU
usage lowers latency. In fact, if we %
intervene by
lowering the CPU limit of a busy service, the service will exhibit
low measured CPU usage while its latency spikes.

Addressing this limitation
requires \textit{causal inference}~\cite{pearl},
which explicitly models cause-and-effect relationships.
Prior work has applied causal reasoning to
microservices
for root cause or counterfactual
analysis~\cite{gan2021sage,murphy,xie2024cloudatlas}. Yet, 
predicting end-to-end latency across diverse
system interventions remains difficult
due to two key challenges (C1 \& C2).

$\diamond$ \textbf{C1:}
{\it Accurately modeling the system dynamics of microservices.} 
(1)~Requests traverse deep RPC call graphs in which
workloads are distributed unevenly across service
instances (replicas)~\cite{slate}, and instance latencies
propagate upstream to shape end-to-end latency.
(2)~Operators focus on tail latencies, which are sensitive to
load skew and contention across heterogeneous resources,
yielding nonlinear latency spikes near saturation~\cite{tailatscale}.
(3)~Standard telemetry omits unobserved factors, such as
shared-resource contention on CPU caches and network queues,
which are costly to instrument directly yet can impact
downstream execution~\cite{zhang2021sinan}.

$\diamond$ \textbf{C2:}
{\it Acquiring data with sufficient interventional coverage
to learn the causal model.} 
Production telemetry consists largely of steady-state observations
with few SLO violations, providing insufficient signal to identify
causal relationships (particularly near resource saturation)~\cite{xie2024cloudatlas}.
Injecting active interventions into production to gather such data
is often unacceptable, as it risks disrupting live traffic.
Conversely, while operators can safely run many controlled experiments
in a {\it staging environment} to expose causal relationships,
staging operates at a small fraction of production scale.
A causal model trained in staging is therefore useful
only if its transfers to the larger-scale production setup.

We present \textbf{\sysname}, a causal performance prediction
framework for cloud microservices that is \textit{invariant} to deployment scale.
\sysname achieves this (and addresses C2)
by integrating causal inference with learning through
a \textit{compositional} design:
it extracts how instance-level variables are generated
by local \textit{causal mechanisms}---functional
relationships that determine a variable from its direct
causes---and composes these variables into
service-level metrics and end-to-end latency
according to system dynamics.

Since instances of the same service exhibit identical local behavioral
patterns,
\sysname learns causal mechanisms at the service level
rather than per instance, keeping model complexity independent of
deployment scale.
When instance counts change, \sysname re-estimates
per-instance workloads and reuses the same local mechanisms to predict
downstream resource states and latencies.
Thus, causal models trained on interventional data in staging
transfer directly to production, even when production telemetry
is purely observational.

To capture the underlying system dynamics in microservices
(and address C1),
\sysname realizes this compositional design
through three core techniques.

\para{Scale-invariant workload propagation}(\S\ref{sec:method:wkld}):
\sysname models load balancing for each service
as a routing distribution that divides incoming workload
across instances regardless of instance count.
These distributions are fitted offline using a set of candidate
statistical models
and compose directly with learned causal mechanisms to
propagate workload across service instances
and determine downstream variables.

\para{Distributional latency propagation}(\S\ref{sec:method:latency}):
\sysname decomposes total instance latency into
local processing time, RPC overhead, and
downstream RPC latency,
and models the causes of each component
with finer granularity than prior work~\cite{gan2021sage},
accounting for
workload, resource configuration, resource state, and other
latency variables.
To predict tail latencies accurately,
\sysname learns and propagates full latency distributions
(rather than point estimates),
and aggregates them into service-level and
end-to-end latencies.

\para{Latent-augmented neural causal models}(\S\ref{sec:model:equation}--\S\ref{sec:model:latent}):
The compositional design of \sysname reduces each mechanism
to a low-dimensional local relationship, allowing
it to parameterize its causal mechanisms using
compact neural networks,
capturing sharp nonlinear latency spikes near
resource saturation without the overhead
or scale-dependence of monolithic deep models.
In addition, to account for partial observability,
\sysname infers two types
of latent variables---appended latents and
latent confounders---trained end-to-end with the
causal mechanisms via conditional variational
inference~\cite{sohn2015learning}.

\smallskip
To systematically evaluate \sysname,
we build \textbf{\bench},
the first benchmark for interventional performance
prediction in cloud microservices.
It offers an automated experimental framework
for collecting paired pre- and post-intervention measurements
(\S\ref{sec:bench:design}),
alongside a query interface encoding both
target interventions and system context
(\S\ref{sec:bench:query}).

\bench features a 3.76~TB interventional
dataset collected by deploying two microservice applications,
Hotel Reservation and Social Network~\cite{deathstarbench},
across a 5-server staging cluster (200 vCPUs)
and a 55-server production-scale Kubernetes cluster (2,200 vCPUs).
This dataset comprises 30,038 controlled runs (3~min each),
spanning both observational telemetry
and 10,061 intervention pairs that directly intervene on
instance count, CPU usage, and local processing delay.
Through \bench's query interface,
operators and researchers can readily 
evaluate interventional performance models
by specifying hypothetical interventions conditioned on
observed system state.

We train \sysname in staging and primarily evaluate its transfer to a real production setting, which is a challenging out-of-distribution generalization task
for performance prediction.
Since existing correlational and causal methods~\cite{graf, gan2021sage, chakraborty2023causil} are not natively designed for interventional performance queries, we adapt each baseline to give it the best possible advantage on our 
workload. 
Across a diverse set of intervention categories, \sysname
reduces the mean absolute error (MAE) of end-to-end latency predictions
by up to 53.2\% and 28.1\% realtive to correlational and causal baselines, respectively.

\section{Background and Motivation}
\label{sec:bg}

\subsection{What-if Analysis for Microservices}
\label{sec:bg:what-if}

Given the current system state and hypothesized system change, the goal of what-if analysis is to predict the expected end-to-end request latency if that change were applied. The system state can include workload characteristics, deployment configurations, and runtime metrics at both the service and instance levels, while system changes include operations such as adjusting service replica counts and resource limits.

\begin{figure}[t]
    \centering
    \includegraphics[width=0.85\columnwidth]{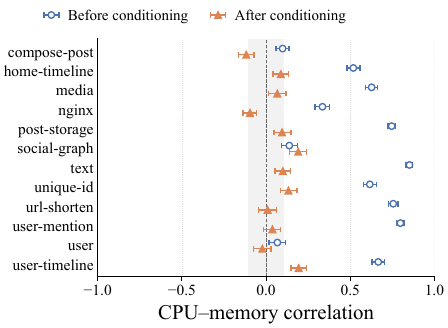}
    \caption{Per-service CPU--memory correlations in  Social Network. Observational correlations does not necessarily reflect causal effects.
    }
    \vspace{-5pt}
    \label{fig:conditioning}
\end{figure}

A natural approach is to learn correlations between system states and performance~\cite{zhang2021sinan, graf}. However, observational correlations may not reflect causal effects under interventions. Considering the case of CPU and memory usage (assumed dependencies in CausIL~\cite{chakraborty2023causil} and SAGE~\cite{gan2021sage}), Figure~\ref{fig:conditioning} shows that median CPU–memory correlation actually {\it decreases} from 0.701 to 0.281 after conditioning on relevant system factors. Coversely, despite weak observational correlations, controlled CPU interventions can {\it increase} RPC overhead by up to 610~ms. What-if analysis techniques need to be carefully designed to avoid unintended effects.

\subsection[Structural Causal Modeling]
{Structural Causal Modeling}
\label{sec:bg:concept}

Structural causal models (SCMs)~\cite{pearl} provide a framework for encoding and manipulating causal dependencies. Their intervention semantics are specified by the two components: %

\para{1. Causal graph.} Causal graph is a directed acyclic graph (DAG) whose edges encode causal dependencies among variables. A variable is a quantity characterizing the application state or behavior. It is either observed (e.g., CPU usage) or unobserved (e.g., contention on shared hardware resources).

\para{2. Structural equations.} Structural equations describing the functional mechanisms underlying each dependency in the graph. An equation $X_i = f_i(\mathrm{Pa}_i, U_i)$ presents how $X_i$ is generated from its causal parents $\mathrm{Pa}_i$ and external inputs $U_i$, which capture other influences. For example, a service's replica count $R$ and incoming workload $W$ jointly determine its per-replica traffic $T$, which in turn affects request latency $L$. The structural equations are $T = f_T(W,R,U_T)$ and $L = f_L(T,U_L)$.

\subsection{Practical Challenges}

In practice, structural causal model (SCM) frameworks fall short on two fronts.

\subsubsection{Capturing Complex Causal Dependencies}
\label{sec:bg:causal_structure}

\begin{figure}[t]
    \centering
    \includegraphics[width=\columnwidth]{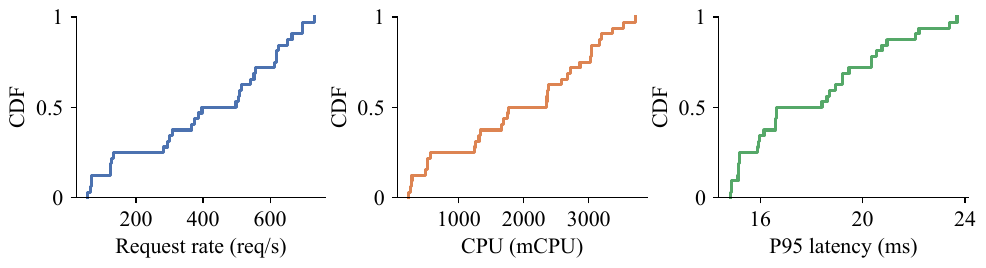}
    \caption{Per-instance request rate, CPU usage, and P95 latency distributions for Social Network's nginx-thrift service with fixed resource configurations and varying loads.}
    \label{fig:social-pod-variability}
\end{figure}

\para{Instance-level variability.} While service call graphs capture dependencies between logical services, each service may comprise multiple instances due to scaling. We observe that these instances can exhibit different workload characteristics, leading to latency variability and resource usages (Figure.~\ref{fig:social-pod-variability}). While this motivates instance-level causal modeling, if we were to learn {separate causal mechanisms for every instance}, this would  incur {\it substantial training costs}, especially in large-scale microservice deployments. Further, mechanisms learned for a fixed set of instances may not {\it generalize} to newly provisioned instances or different scales.

\para{Partial observability.} In practice, some metrics can incur {\it high profiling overhead} and are typically left uninstrumented as latent factors. Unfortunately, they can introduce unexplained {\it latency variability} or {\it confound observed relationships}. For example, contention for shared CPU caches and packet queues is costly to instrument but can affect
multiple RPCs, inducing spurious correlations among
their latencies. Although causal discovery algorithms such as PC~\cite{pc} and FCI~\cite{spirtes1993causation,fci} help identify causal relationships from observed data, they struggle to maintain accuracy in the presence of latent confounders. Proxy metrics is a possibility, but identifying proxies requires deep domain knowledge.

\begin{tcolorbox}[
  width=\linewidth,
  top=0pt, bottom=-8pt,
  left=6pt, right=6pt,
  colback=white, colframe=white]
  \textit{\textbf{Takeaway \#1:} Accurate causal modeling must capture instance-level behavior under partial observability.}
\end{tcolorbox}

\subsubsection{Acquiring representative causal data}

\begin{figure}[t]
    \centering
    \includegraphics[width=\columnwidth]
    {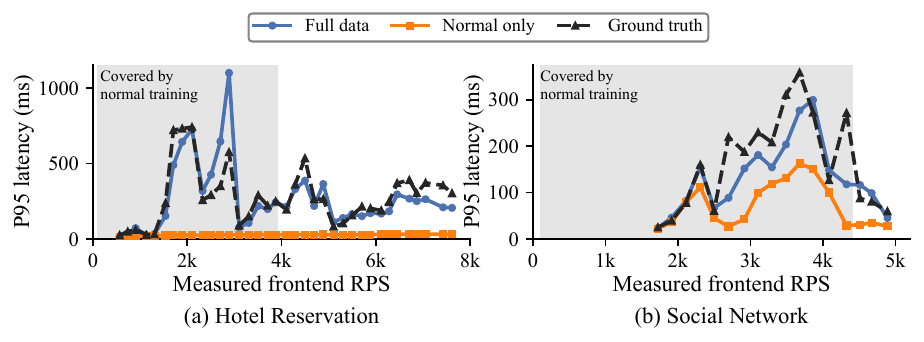}
    \caption{P95 latency predictions on heavy-workload test runs for two applications. Production telemetry primarily captures steady-state behavior (gray area above), highlighting the challenge in acquiring representative causal data for diverse interventions.
    }
    \label{fig:normal-to-heavy}
\end{figure}

Learning accurate causal models requires analyzing %
outcomes under diverse interventions. This is particularly important near
resource saturation, where even small changes can cause sharp performance impacts. Not only does production telemetry provide limited evidence of such behavior, but active interventions could also {\it increase the risk of disruptions}. Figure~\ref{fig:normal-to-heavy} shows how production telemetry primarily captures steady-state behavior. Although staging environments enable safer experimentation, the {\it combinatorial space} of possible interventions makes comprehensive data collection impractical. Staging operates at smaller scales than production, raising the challenge of {\it transferring} learned causal mechanisms across deployment scales.

\begin{tcolorbox}[
  width=\linewidth,
  top=0pt, bottom=-8pt,
  left=6pt, right=6pt,
  colback=white, colframe=white]
  \textit{\textbf{Takeaway \#2:} Accurate causal modeling requires systematic learning from staging interventions and generalization to production-scale deployments.} 
\end{tcolorbox}

\section{Mallorn}
\label{sec:method}

\subsection{Overview}

\begin{figure}[t]
    \centering
    \includegraphics[width=\linewidth]{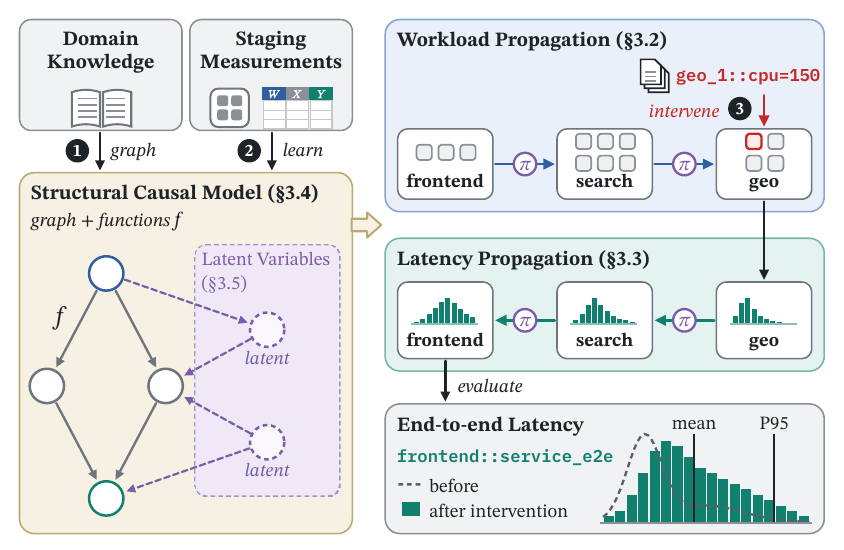}
    \caption{Overview of \sysname framework.
    }
    \label{fig:mallorn}
\end{figure}

\sysname is a scale-invariant causal performance prediction framework
for cloud microservices. It answers interventional performance queries
(i.e., what-if questions about performance) that commonly arise during
routine operations, such as: how \textit{would} changing a service's replica
count or CPU usage affect end-to-end latency?
Rather than relying on brittle observational correlations for latency
prediction, \sysname captures cause-and-effect relationships using
a compositional structural causal model (SCM)~\cite{pearl}.

Specifically, \sysname models system variables
(e.g., resource state and latency) at the instance level
to capture load skew across replicas, while sharing
the underlying causal mechanisms (structural functions in the SCM)
across all instances of the same service.
This sharing keeps model complexity independent of replica count
and allows causal mechanisms learned from controlled interventions
in small-scale staging to transfer directly to production scale.
To account for partial observability, \sysname further augments
these mechanisms with appended latents, which preserve
information during causal propagation, and latent
confounders, which model unobserved common causes.
Table~\ref{tab:notation} summarizes the notation used in the design.

Given an entry workload, deployment configuration, and intervention query,
\sysname generates instance-level variables by evaluating structural
functions along the causal graph.
Starting at the entry service, \sysname propagates workloads downstream,
using service-level routing distributions to allocate incoming workloads
across instances and predicting each instance's resource state
and outgoing workload.
In the reverse direction, \sysname propagates latency distributions upstream,
predicting instance latencies from local execution
and downstream RPCs and aggregating these distributions
via the same routing fractions to obtain the end-to-end latency distribution.

Figure~\ref{fig:mallorn} illustrates the workflow of
\sysname.
\stepcircle{1}~Using domain knowledge, \sysname
constructs a compositional causal model through
scale-invariant workload propagation
(\S\ref{sec:method:wkld}) and distributional latency
propagation (\S\ref{sec:method:latency}).
\stepcircle{2}~From staging measurements, \sysname
fits routing distributions and trains the causal model
in two stages: first learning structural functions
independently (\S\ref{sec:model:equation}) and then
jointly training the latent-augmented model
(\S\ref{sec:model:latent}).
\stepcircle{3}~Given an intervention query, \sysname fixes
the intervened variables and propagates effects through 
the remaining structural equations to predict the
end-to-end latency distribution.

\begin{table}[t]
    \centering
    \small
    \setlength{\tabcolsep}{3pt}
    \renewcommand{\arraystretch}{1.15}
    \setlength{\aboverulesep}{1pt}
    \setlength{\belowrulesep}{1pt}
    \begin{tabularx}{\columnwidth}{@{}lX@{}}
        \toprule
        Symbol & Description \\
        \midrule
        $C_u$
            & Resource configuration of service $u$ (e.g., CPU request) \\
        $N_u$
            & Number of instances (replicas) of service $u$ \\
        $W_{u_i}^{\mathrm{in}}$, $W_{u_i\to v}^{\mathrm{out}}$
            & Incoming \& outgoing workloads (RPS) of instance $u_i$ \\
        $X_{u_i}$
            & Resource state (CPU/memory/network) of instance $u_i$ \\
        $Y_{u_i}^{\mathrm{self}}$
            & Local processing time of instance $u_i$ \\
        $Y_{u_i \to v}^{\mathrm{tax}}$
            & RPC overhead from instance $u_i$ to service $v$ \\
        $Y_{u_i \to v}^{\mathrm{rpc}}$
            & Total RPC latency from instance $u_i$ to service $v$ \\
        $Y_{u_i}$
            & Total latency of instance $u_i$ \\
        $W_v$, $X_v$, $Y_v$
        & Service-level aggregate variables of $v$\\
        \midrule
        $H_u^W$, $H_u^X$
        & Appended latents for workload and resource of $u$ \\
        $Z_u^X$, $Z_u^Y$
        & Latent confounders for resource and latency of $u$ \\
        \midrule
        $\operatorname{pa}(\cdot)$
        & Direct causes (causal parents) of a variable \\
        $\operatorname{ch}(\cdot)$
        & Direct effects (causal children) of a variable \\
        \bottomrule
    \end{tabularx}
    \caption{Notation. Service $u$ calls service $v$, with instances
    denoted by $u_i$ and $v_j$. All latency variables
    ($Y$) denote distributions.}
    \label{tab:notation}
\end{table}

\subsection{Scale-invariant Workload Propagation}
\label{sec:method:wkld}

To support scale-invariant workload propagation across varying replica counts, \sysname abstracts how load balancers and sidecar proxies distribute workload into a parametric routing distribution.
In practice, routing between caller and callee instances can depend on dynamic placement policies (e.g., preferring colocated instances). 
Rather than tracking placement-specific rules across every instance pair, \sysname approximates routing at the service level, assuming that requests to service $v$ follow the same distribution across its $N_v$ instances regardless of the caller. 
We parameterize routing to service $v$ as a vector $\pi_v = (\pi_{v_1}, \dots, \pi_{v_{N_v}})$, where $\pi_{v_j}$ denotes the fraction of requests routed to instance $v_j$, and $N_v$ denotes the number of instances of service $v$.

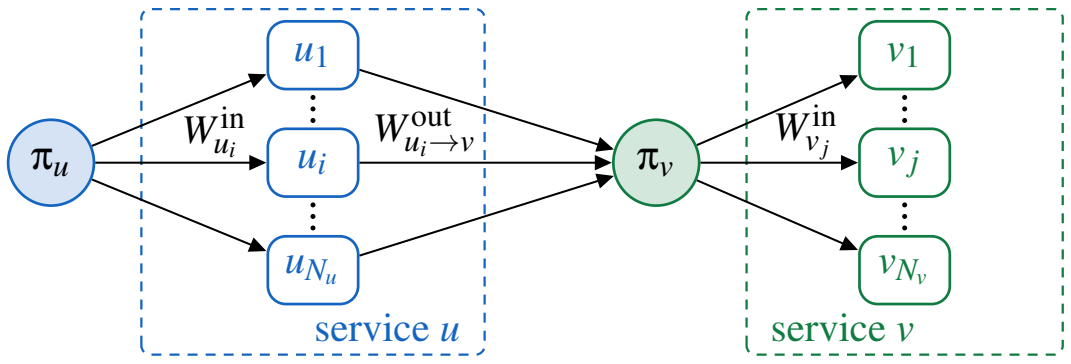
\begin{figure}[t]
    \centering
    \scalebox{0.85}{%
    \begin{tikzpicture}[x=1pt, y=0.85pt, font=\small]
        \draw[svcu] (30,-50) rectangle (106,40);
        \draw[svcv] (164,-50) rectangle (234,40);

        \node[policy, draw=uColor, fill=uFill] (piu) at (10,0)  {$\pi_u$};
        \node[policy, draw=vColor, fill=vFill] (piv) at (144,0) {$\pi_v$};

        \node[podsq, draw=uColor, text=uColor] (u1) at (68,28)  {$u_1$};
        \node[podsq, draw=uColor, text=uColor] (ui) at (68,0)   {$u_i$};
        \node[podsq, draw=uColor, text=uColor] (un) at (68,-28) {$u_{N_u}$};

        \node[podsq, draw=vColor, text=vColor] (v1) at (199,28)  {$v_1$};
        \node[podsq, draw=vColor, text=vColor] (vj) at (199,0)   {$v_j$};
        \node[podsq, draw=vColor, text=vColor] (vn) at (199,-28) {$v_{N_v}$};

        \foreach \c in {14,-14} \foreach \d in {-3,0,3} {
            \fill (68,{\c+\d})  circle (0.55pt);
            \fill (199,{\c+\d}) circle (0.55pt);
        }

        \draw[scmedge] (piu) -- (u1);
        \draw[scmedge] (piu) -- (ui);
        \draw[scmedge] (piu) -- (un);
        \node[alabel] at (46.4,8) {$W_{u_i}^{\mathrm{in}}$};

        \draw[scmedge] (u1) -- (piv);
        \draw[scmedge] (ui) -- (piv);
        \draw[scmedge] (un) -- (piv);
        \node[alabel] at (92.9,8) {$W_{u_i \to v}^{\mathrm{out}}$};

        \draw[scmedge] (piv) -- (v1);
        \draw[scmedge] (piv) -- (vj);
        \draw[scmedge] (piv) -- (vn);
        \node[alabel] at (177.4,8) {$W_{v_j}^{\mathrm{in}}$};

        \node[tagu, anchor=east] at (102,-43) {service $u$};
        \node[tagv, anchor=west] at (168,-43) {service $v$};
    \end{tikzpicture}}
    \caption{
        Workload propagation from service $u$ to service $v$
        through aggregation and routing.
    }
    \label{fig:instance-routing}
\end{figure}

\para{Workload propagation across services.}
Given $\pi_v$, \sysname computes instance $v_j$'s incoming workload $W_{v_j}^{\mathrm{in}}$ 
from upstream services (Figure~\ref{fig:instance-routing}). 
For each caller $u$, \sysname sums the outgoing workloads directed to $v$ across all $N_u$ instances, concatenates these per-service totals to
preserve caller-specific workload features, and weights the resulting vector by $\pi_{v_j}$:
\begin{equation}
    \label{eq:workload-routing}
    W_{v_j}^{\mathrm{in}}
    =
    \pi_{v_j}
    \underset{u \in \mathrm{callers}(v)}{\operatorname{Concat}}
    \left[
        \sum_{i=1}^{N_u} W_{u_i \to v}^{\mathrm{out}}
    \right]
\end{equation}

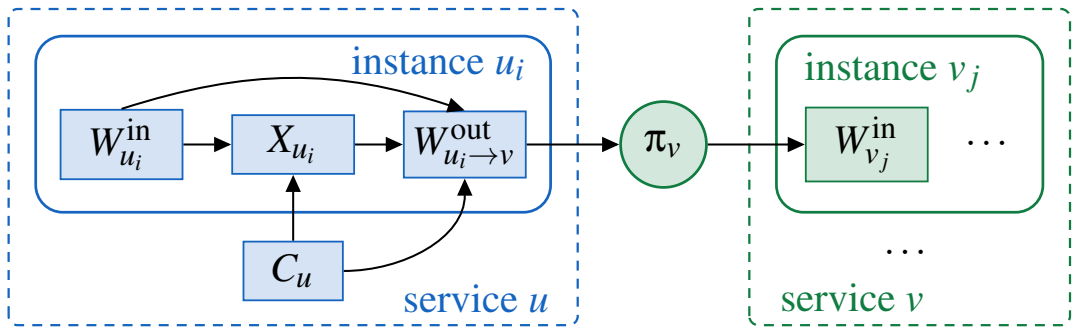
\begin{figure}[t]
    \centering
    \scalebox{0.85}{%
    \begin{tikzpicture}[x=1pt, y=1pt, font=\small]
        \draw[svcu] (-3,-40) rectangle (123,30);
        \draw[podu] (3,-15) rectangle (117,24);
        \draw[svcv] (161,-40) rectangle (232,30);
        \draw[podv] (167,-15) rectangle (226,24);

        \node[varu] (win)  at (22,0)   {$W_{u_i}^{\mathrm{in}}$};
        \node[varu] (xu)   at (60,0)   {$X_{u_i}$};
        \node[varu] (wout) at (98,0)   {$W_{u_i \to v}^{\mathrm{out}}$};
        \node[varu, minimum width=22pt] (cu) at (60,-28) {$C_u$};

        \node[policy, draw=vColor, fill=vFill] (pi) at (142,0) {$\pi_v$};

        \node[varv] (wv) at (187,0) {$W_{v_j}^{\mathrm{in}}$};
        \node (dots) at (214,0) {$\cdots$};
        \node at (196,-24) {$\cdots$};

        \draw[scmedge] (win) -- (xu);
        \draw[scmedge] (xu) -- (wout);
        \draw[scmedge] (win.north) to[bend left=18] (wout.north);
        \draw[scmedge] (cu.north) -- (xu.south);
        \draw[scmedge] (cu.east) to[out=0, in=-90] (wout.south);
        \draw[scmedge] (wout.east) -- (pi.west);
        \draw[scmedge] (pi.east) -- (wv.west);

        \node[tagu, anchor=east] at (113,18) {instance $u_i$};
        \node[tagu, anchor=east] at (118,-34) {service $u$};
        \node[tagv, anchor=east] at (214,16) {instance $v_j$};
        \node[tagv, anchor=east] at (201,-34) {service $v$};
    \end{tikzpicture}}
    \caption{
        Workload propagation within an instance.
        For clarity, $X$ represents three distinct resource
        variables (CPU, memory, and network) with the same
        causal dependencies.
    }
    \label{fig:workload-propagation}
\end{figure}

\para{Workload propagation within instances.}
Figure~\ref{fig:workload-propagation} shows the causal dependencies
within an instance. The resource states $X_{u_i}$ (CPU, memory, and
network) depend on the incoming workload $W_{u_i}^{\mathrm{in}}$ and
resource configuration $C_u$ (e.g., resource requests and limits). 
Together with $W_{u_i}^{\mathrm{in}}$ and $C_u$, these resource 
states $X_{u_i}$ in turn determine the outgoing workload $W_{u_i \to v}^{\mathrm{out}}$ sent to downstream callees.

\para{Learning routing distributions.}
To instantiate $\pi_v$, \sysname fits a routing distribution offline from observed per-instance request fractions across the $N_v$ instances of service $v$, evaluating four candidate models:
(1)~uniform routing ($\pi_{v_j}=1/N_v$);
(2)~random-request allocation;
(3)~connection allocation; and
(4)~symmetric Dirichlet routing.

For each service, \sysname fits the candidate distributions
and selects the one with the lowest cross-validated energy
score~\cite{gneiting2007strictly}. This  quantifies the discrepancy between predicted and observed multivariate routing distributions.
Each candidate family uses fitted parameters shared across
replica counts. For example, a connection-allocation model
with 40 effective connections samples connection counts
$\mathbf{k}\sim\operatorname{Multinomial}(40,\frac{1}{N_v}\mathbf{1}_{N_v})$
and computes routing fractions as $\pi_v=\mathbf{k}/40$.
This enables scale-invariant workload propagation without
refitting.

\subsection{Distributional Latency Propagation}
\label{sec:method:latency}

Whereas workload propagates downstream along the call graph, 
latency propagates upstream. 
Since RPCs from a caller instance $u_i$ to a service $v$ may be served by multiple instances of $v$,
exactly aggregating instance-pair latency distributions ($u_i \to v_j$) would require knowing the fraction of RPCs routed from $u_i$ to each instance $v_j$. 
Following the service-level routing abstraction, \sysname instead models RPC latency between a caller instance and a callee service ($u_i \to v$).

\begin{figure}[t]
    \centering
    \scalebox{0.85}{%
    \begin{tikzpicture}[x=1pt, y=0.85pt, font=\small]
        \def\ta{56}  \def\tb{104} \def\tc{122}
        \def\td{180} \def\te{198} \def\tf{226}
        \def\yu{80}  \def\yv{64}

        \foreach \x in {\ta,\tb,\tc,\td,\te,\tf} \draw[guide] (\x,\yu) -- (\x,-23);

        \draw[draw=uColor!35, line width=0.5pt] (44,\yu) -- (232,\yu);
        \draw[draw=vColor!35, line width=0.5pt] (44,\yv) -- (232,\yv);
        \node[tagu, anchor=east] at (40,\yu) {instance $u_i$};
        \node[tagv, anchor=east] at (40,\yv) {service $v$};

        \draw[line width=0.7pt] (\ta,\yu) -- (\tb,\yu);
        \draw[scmedge, line width=0.7pt] (\tb,\yu) -- (\tc,\yv);
        \draw[line width=0.7pt] (\tc,\yv) -- (\td,\yv);
        \draw[scmedge, line width=0.7pt] (\td,\yv) -- (\te,\yu);
        \draw[line width=0.7pt] (\te,\yu) -- (\tf,\yu);

        \node[cnum] at (\ta,\yu+7) {1};  \node[cnum] at (\tb,\yu+7) {2};
        \node[cnum] at (\te,\yu+7) {5};  \node[cnum] at (\tf,\yu+7) {6};
        \node[cnum] at (\tc,\yv-7) {3};  \node[cnum] at (\td,\yv-7) {4};

        \node[span, draw=uColor, fill=uFill] at ($(\ta,46)!0.5!(\tb,46)$)
            [minimum width=\tb pt-\ta pt] {};
        \node[span, draw=uColor, fill=uFill] at ($(\te,46)!0.5!(\tf,46)$)
            [minimum width=\tf pt-\te pt] {};
        \node[span, draw=rColor, fill=rFill] at ($(\tb,30)!0.5!(\tc,30)$)
            [minimum width=\tc pt-\tb pt] {};
        \node[span, draw=rColor, fill=rFill] at ($(\td,30)!0.5!(\te,30)$)
            [minimum width=\te pt-\td pt] {};
        \node[span, draw=rColor, fill=rFill] at ($(\tb,14)!0.5!(\te,14)$)
            [minimum width=\te pt-\tb pt] {};
        \node[span, draw=vColor, fill=vFill] at ($(\tc,-2)!0.5!(\td,-2)$)
            [minimum width=\td pt-\tc pt] {};
        \node[span, draw=uColor, fill=uFill] at ($(\ta,-18)!0.5!(\tf,-18)$)
            [minimum width=\tf pt-\ta pt] {};

        \node[font=\small, anchor=east] at (40,46)  {$Y_{u_i}^{\mathrm{self}}$};
        \node[font=\small, anchor=east] at (40,30)  {$Y_{u_i \to v}^{\mathrm{tax}}$};
        \node[font=\small, anchor=east] at (40,14)  {$Y_{u_i \to v}^{\mathrm{rpc}}$};
        \node[font=\small, anchor=east] at (40,-2)  {$Y_{v}$};
        \node[font=\small, anchor=east] at (40,-18) {$Y_{u_i}$};
    \end{tikzpicture}}
    \caption{
        RPC anatomy from instance $u_i$ to instances in service $v$.
    }
    \label{fig:rpc-timeline}
\end{figure}
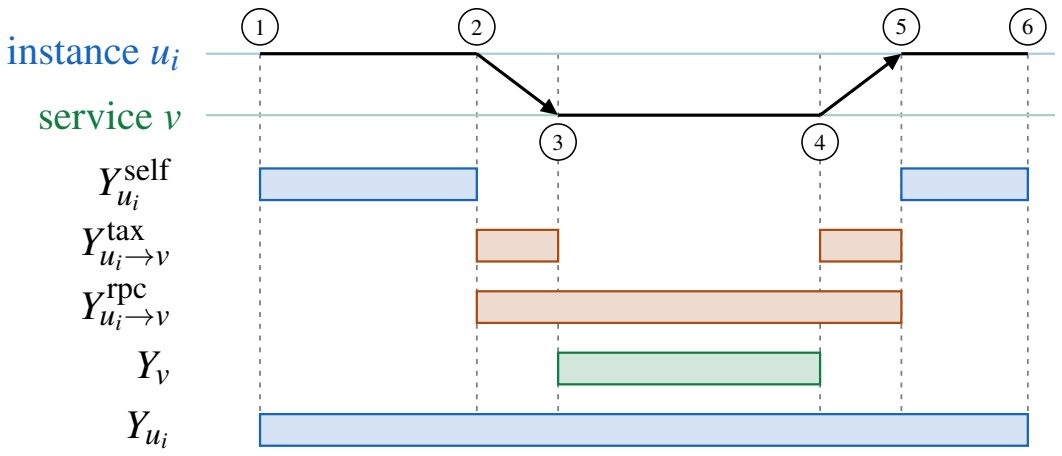

\para{Latency decomposition.}
Since local execution and downstream RPCs involve distinct causal mechanisms, 
\sysname decomposes request latency into four variables (Figure~\ref{fig:rpc-timeline}):
(i)~{\it self latency} ($Y_{u_i}^{\mathrm{self}}$), the local
processing time of instance $u_i$;
(ii)~{\it RPC tax} ($Y_{u_i\to v}^{\mathrm{tax}}$), the overhead
of request and response transmission and network-stack
processing;
(iii)~{\it RPC latency} ($Y_{u_i\to v}^{\mathrm{rpc}}$), the
full RPC duration observed by the caller; and
(iv)~{\it instance latency} ($Y_{u_i}$), the total latency
of requests served by instance $u_i$.

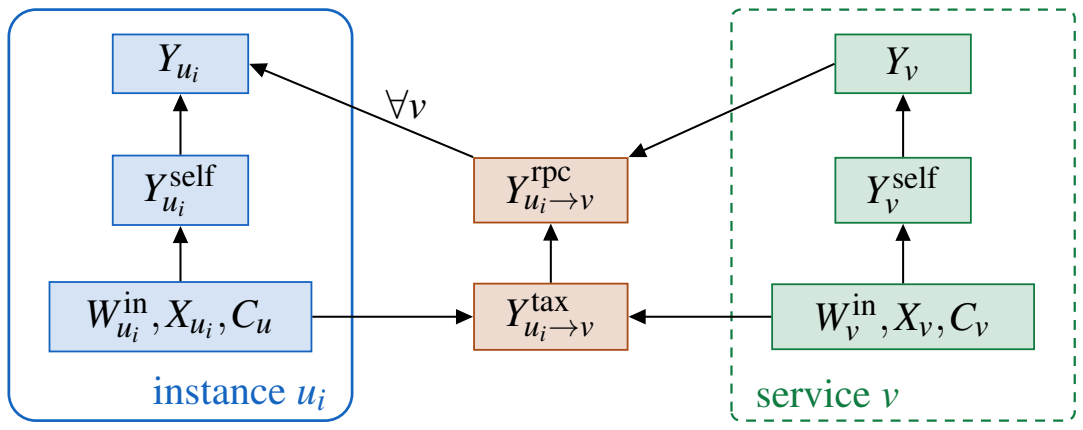
\begin{figure}[t]
    \centering
    \scalebox{0.85}{%
    \begin{tikzpicture}[x=1pt, y=1pt, font=\small]
        \draw[podu] (0,-23)   rectangle (76,68);
        \draw[svcv] (160,-23) rectangle (236,68);

        \node[varu, minimum width=58pt] (pau) at (38,0)
            {$W_{u_i}^{\mathrm{in}}, X_{u_i}, C_u$};
        \node[varu, minimum width=30pt] (yself) at (38,28)
            {$Y_{u_i}^{\mathrm{self}}$};
        \node[varu, minimum width=30pt] (ypod)  at (38,56)
            {$Y_{u_i}$};

        \node[varr, minimum width=34pt] (ytax) at (120,0)
            {$Y_{u_i \to v}^{\mathrm{tax}}$};
        \node[varr, minimum width=34pt] (yrpc) at (120,28)
            {$Y_{u_i \to v}^{\mathrm{rpc}}$};

        \node[varv, minimum width=58pt] (pav) at (198,0)
            {$W_{v}^{\mathrm{in}}, X_{v}, C_v$};
        \node[varv, minimum width=30pt] (yselfv) at (198,28)
            {$Y_{v}^{\mathrm{self}}$};
        \node[varv, minimum width=30pt] (ypodv)  at (198,56)
            {$Y_{v}$};

        \draw[scmedge] (pau)  -- (yself);
        \draw[scmedge] (yself) -- (ypod);
        \draw[scmedge] (pav)  -- (yselfv);
        \draw[scmedge] (yselfv) -- (ypodv);
        \draw[scmedge] (pau.east) -- (ytax.west);
        \draw[scmedge] (pav.west) -- (ytax.east);
        \draw[scmedge] (ytax) -- (yrpc);
        \draw[scmedge] (ypodv.west) -- (yrpc.north east);
        \draw[scmedge] (yrpc.north west) -- (ypod.east);
        \node[alabel] at (88,47) {$\forall v$};

        \node[tagu, anchor=east] at (72,-17) {instance $u_i$};
        \node[tagv, anchor=west] at (164,-17) {service $v$};
    \end{tikzpicture}}
    \caption{
        Causal graph for latency propagation.
    }
    \label{fig:latency-propagation}
\end{figure}

\para{Latency propagation.}
To propagate latency upstream across these variables, 
\sysname models the causal dependencies of each component (Figure~\ref{fig:latency-propagation}):
\begin{itemize}[leftmargin=*,topsep=2pt,itemsep=-2pt]
    \item Self latency ($Y_{u_i}^{\mathrm{self}}$) depends on instance $u_i$'s incoming workload $W_{u_i}^{\mathrm{in}}$, resource states $X_{u_i}$, and configuration $C_u$.
    \item RPC tax ($Y_{u_i\to v}^{\mathrm{tax}}$) depends on the states of both endpoints. 
    Consistent with the $u_i \to v$ granularity, 
    \sysname avoids pairwise modeling $Y_{u_i\to v_j}^{\mathrm{tax}}$ by retaining caller $u_i$'s instance-level state while approximating callee service $v$'s state via aggregation.

    \item RPC latency ($Y_{u_i\to v}^{\mathrm{rpc}}$) depends on the RPC tax $Y_{u_i\to v}^{\mathrm{tax}}$ and the callee's service-level latency $Y_v$.

    \item Instance latency ($Y_{u_i}$) depends on $u_i$'s self latency $Y_{u_i}^{\mathrm{self}}$ and the RPC latencies $\{Y_{u_i\to v}^{\mathrm{rpc}}\}_{v \in \mathrm{callees}(u)}$.
\end{itemize}

\para{Aggregation across instances.}
To obtain the service-level variables needed for RPC tax, \sysname 
aggregates quantities across all $N_v$ instances of 
service $v$ via routing-weighted averages, approximating the callee's 
incoming workload and resource states as $W_v^{\mathrm{in}}$ and $X_v$.
For service latency, by contrast, routing-weighted aggregation captures
exact system behaviors. Each instance $v_j$ serves
a fraction $\pi_{v_j}$ of requests to $v$ and thus
contributes the same share of latency samples:
\begin{equation}
    Y_v = \sum_{j=1}^{N_v} \pi_{v_j} Y_{v_j}.
    \label{eq:latency_aggregation}
\end{equation}

\para{Latency distributions.}
To aggregate latencies under load skew, \sysname must
account for latency differences across
instances. While service mean latency is a routing-weighted average
of instance means, service tail latencies cannot generally
be recovered from per-instance means and percentiles. To preserve full distributional information, \sysname 
represents each $Y$ as a normalized histogram over shared bins and 
applies this weighted sum directly to the bin probabilities.
From these histograms, \sysname recovers both mean and tail latencies at the instance and service levels.

\subsection{Structural Causal Model}
\label{sec:model:equation}

\subsubsection{Structural equations}
\label{sec:structural_eqs}

While the causal graph specifies dependencies among system variables, it %
we still need to define how their values are generated.
To model the underlying data-generating process,
\sysname composes structural functions representing
local causal mechanisms according to system dynamics.
\sysname expresses known system behaviors analytically, such as workload routing and latency aggregation, and learns the remaining functions from measurements.

With this SCM formulation, \sysname estimates the effect
of an intervention $\mathrm{do}(X=x')$ by replacing the
structural equation for $X$ with $X := x'$ and evaluating
the remaining equations.
For example, intervening on an instance's CPU usage leaves its incoming workload unchanged while propagating effects downstream along workload dependencies and upstream along latency dependencies to estimate end-to-end application latency.

To instantiate these equations for microservices, \sysname
models instance-level variables using structural functions
shared at the service level, allowing functions learned
in staging to be reused in production.
Without modeling separate exogenous 
noises, the structural equations for instance $u_i$ are:
\begin{align}
    X_{u_i} &:= f_u^{X}\big(W_{u_i}^{\mathrm{in}}, C_u\big),
        \label{eq:scm-x} \\
    W_{u_i}^{\mathrm{out}} &:= f_u^{\mathrm{out}}\big(W_{u_i}^{\mathrm{in}},
        X_{u_i}, C_u\big),
        \label{eq:scm-wout} \\
    Y_{u_i}^{\mathrm{self}} &:= f_u^{\mathrm{self}}\big(W_{u_i}^{\mathrm{in}},
        X_{u_i}, C_u\big),
        \label{eq:scm-self} \\
    Y_{u_i \to v}^{\mathrm{tax}} &:= f_{u \to v}^{\mathrm{tax}}\big(
        W_{u_i}^{\mathrm{in}}, X_{u_i}, C_u,
        W_{v}^{\mathrm{in}}, X_{v}, C_v\big),
        \label{eq:scm-tax} \\
    Y_{u_i \to v}^{\mathrm{rpc}} &:= f_{u \to v}^{\mathrm{rpc}}\big(
        Y_{u_i \to v}^{\mathrm{tax}}, Y_{v}\big),
        \label{eq:scm-rpc} \\
    Y_{u_i} &:= f_u\big(Y_{u_i}^{\mathrm{self}},
        \{Y_{u_i \to v}^{\mathrm{rpc}}\}_{v \in \mathrm{callees}(u)}\big).
        \label{eq:scm-pod}
\end{align}

For a fixed service call graph, sharing structural
functions keeps model complexity independent of instance counts.

\subsubsection{Learning structural functions}
\label{sec:method:scm:func}

\sysname parameterizes the learned structural functions (Equations~\ref{eq:scm-x}--\ref{eq:scm-pod}) as multilayer perceptrons (MLPs)~\cite{mlp} to capture nonlinear system behaviors, such as sharp latency spikes near resource saturation. 
Because latency variables are represented as histograms (\S\ref{sec:method:latency}), 
\sysname reduces input dimensionality by encoding input histograms via their mean and selected percentiles, while latency-predicting MLPs output bin probabilities via softmax. 
Routing-weighted aggregation (Equation~\ref{eq:latency_aggregation}) still operates directly on the full histograms.

\para{Supervised learning.}
\sysname first trains each structural function independently via supervised learning on staging measurements of its target variable and causal parents. 
To handle heavy-tailed workloads and sharp latency spikes, 
\sysname trains numerical variables ($W^{\mathrm{out}}, X$) with normalized Huber loss in log space and latency distributions ($Y$) with a combination of KL divergence and a Huber penalty on mean and tail statistics:
\begin{gather*}
    \mathcal{L}_{\mathrm{num}}
    = \sum_{W^{\mathrm{out}}}
        \operatorname{Huber}(W^{\mathrm{out}},\hat{W}^{\mathrm{out}})
    + \sum_X \operatorname{Huber}(X,\hat{X}), \\
    \mathcal{L}_{\mathrm{lat}}
    = \sum_Y \left[
        \mathrm{KL}(Y\|\hat{Y})
        + \lambda_{\mathrm{stats}} \operatorname{Huber}\big(
            \operatorname{stats}(Y),
            \operatorname{stats}(\hat{Y})
        \big)
    \right],
\end{gather*}
where $\hat{W}^{\mathrm{out}}$, $\hat{X}$, and $\hat{Y}$
denote the corresponding predictions, $\operatorname{stats}(\cdot)$
extracts mean and tail latencies, and
$\lambda_{\mathrm{stats}}$ weights the statistics penalty.

\subsection{Latent Variables}
\label{sec:model:latent}
To capture partial observability (\S\ref{sec:bg:causal_structure}), \sysname augments the structural equations with appended latents and latent confounders and learns their representations during training.

\subsubsection{Latent-augmented neural causal models}
\label{sec:method:latent_model}

\para{Appended latents.}
Even when a variable is measured, its value may not
retain all information from its causal parents needed
by downstream mechanisms.
For example, average CPU usage misses fine-grained burstiness, 
which affects latency but may be inferred
from workload characteristics.
To preserve such information during causal propagation,
\sysname augments incoming workload, resource states,
and outgoing workload with appended latents $H$.

Unlike workloads, appended latents lack physical semantics
and thus have no natural routing or aggregation rules.
\sysname therefore computes them from service-level
variables and shares them across all instances of service $u$:
\begin{equation}
    H_u^W := h_u^W\big(W_u, \operatorname{pa}(W_u)\big), \quad
    H_u^X := h_u^X\big(X_u, \operatorname{pa}(X_u)\big),
    \label{eq:append-latent-input}
\end{equation}
where $\operatorname{pa}(\cdot)$ denotes the service-level causal parents of each variable. 
Downstream mechanisms take instance-level variables
and their corresponding appended latents
as inputs.

\para{Latent confounders.}
While appended latents preserve information from
causal parents, they do not capture unobserved
confounders, such as contention for shared CPU caches and
network queues, that jointly affect multiple system
variables.
Ignoring these shared effects may lead to inaccurate
predictions of correlated changes in latency components
and their impact on end-to-end application latency.

\sysname introduces two latent confounders for each
service $u$: $Z_u^X$ as a common cause of CPU, memory,
and network states and their appended latents, and
$Z_u^Y$ as a common cause of self latency and RPC taxes.
Both confounders are shared across instances of the
same service.

Since unobserved factors such as resource contention
may vary across deployment configurations, \sysname
models these confounders based on the deployment
context $G$, which includes instance density, workload
intensity relative to CPU capacity, and replica
configuration:
\begin{equation}
    Z_u^X := g_u^X(G), \quad
    Z_u^Y := g_u^Y(G).
    \label{eq:latent-confounders}
\end{equation}

\subsubsection{Learning the latent-augmented model}
\label{sec:method:latent_train}

Without direct supervision, 
\sysname learns them via conditional variational inference~\cite{sohn2015learning}. 
For each stochastic latent variable, 
\sysname parameterizes both a prior conditioned on its causal parents and a posterior conditioned on additional training-time measurements as diagonal Gaussians.

\para{Priors.}
Following Equations~\ref{eq:append-latent-input} and~\ref{eq:latent-confounders}, 
\sysname predicts the mean and standard deviation of each diagonal Gaussian prior from its conditioning inputs via MLPs:
\begin{equation*}
    p_H = p(H_u \mid \operatorname{pa}(H_u)), \quad
    p_Z = p(Z_u \mid G).
\end{equation*}

\para{Posteriors.}
During training, \sysname conditions appended latent posteriors on downstream measurements. 
For a workload latent $H_u^W$,
\begin{equation*}
    q_H = q\big(H_u^W \mid
        \operatorname{pa}(H_u^W),
        \operatorname{ch}(W_u),
        \operatorname{pa}(\operatorname{ch}(W_u))\big),
\end{equation*}
where $\operatorname{ch}(W_u)$ denotes the measured
children of $W_u$, and
$\operatorname{pa}(\operatorname{ch}(W_u))$ their other
measured numerical parents, included to account for
their effects on downstream variables.
The posterior for resource latents is defined similarly.

For latent confounders, 
\sysname instead conditions the posterior on prediction residuals to isolate unobserved shared effects:
\begin{equation*}
    q_Z = q\big(Z_u \mid G,
        \Delta\operatorname{ch}(Z_u)\big),
\end{equation*}
where $\Delta\operatorname{ch}(Z_u)$ denotes the
residuals between measured and predicted values
of the observed children of $Z_u$.

\para{Joint training.}
Initialized from pretrained structural functions (\S\ref{sec:model:equation}), \sysname jointly optimizes all structural functions, priors, and posteriors across three forward passes per batch: two conditioned on measured causal parents using prior and posterior latent samples, and one rolled out over predicted causal parents using prior samples to match inference-time execution. As inference relies solely on the priors, \sysname regularizes them toward the posteriors via KL divergence.
The joint training objective is:
\begin{gather*}
    \mathcal{L}
    = \mathcal{L}_{\mathrm{num}}
    + \mathcal{L}_{\mathrm{lat}}
    + \beta\mathcal{K}, \\
    \mathcal{K}
    = \sum_H \mathrm{KL}(q_H\|p_H)
    + \sum_Z \mathrm{KL}(q_Z\|p_Z).
\end{gather*}
where both prediction losses are weighted sums over
the three forward passes, and
$\beta$ controls KL regularization.

To improve intervention predictions, \sysname interleaves training updates with additional interventional updates
using paired runs before and after interventions.

\begingroup
\setlength{\floatsep}{8pt plus 2pt minus 1pt}
\setlength{\textfloatsep}{12pt plus 2pt minus 2pt}
\setlength{\intextsep}{8pt plus 2pt minus 1pt}
\setlength{\dblfloatsep}{8pt plus 2pt minus 1pt}
\setlength{\dbltextfloatsep}{12pt plus 2pt minus 2pt}
\captionsetup{skip=6pt}
\section{DorBench: Intervention Benchmark Design}
\label{sec:bench}

Among existing microservice benchmarks, DeathStarBench~\cite{deathstarbench} is widely used and provides representative applications and workloads for studying microservices performance. However, evaluating the accuracy of intervention predictions requires ground-truth measurements of performance changes under a diverse set of controlled interventions. To this end, we design DorBench, an intervention benchmark that extends DeathStarBench with intervention scenarios motivated by common operational needs and collects performance measurements before and after each intervention. DorBench consists of two components: (1) an experimental framework for intervention design and ground-truth collection (\S\ref{sec:bench:design}), and (2) a query generator that systematically constructs intervention queries from these measurements (\S\ref{sec:bench:query}).

\subsection{Experimental Framework}
\label{sec:bench:design}

\para{Benchmark architecture.}
Figure~\ref{fig:bench-arch} shows the architecture of DorBench.
We deploy two DeathStarBench applications, Hotel Reservation and Social Network, on a Kubernetes cluster.
An experiment controller executes a plan runner that first collects baseline runs and then intervention runs. The following sections describe each component in detail.
For each run, the controller deploys a configuration, generates traffic using Locust~\cite{locust}, and applies at most one intervention.
A data collector gathers all metrics from Prometheus~\cite{prometheus}. Istio~\cite{istio}, and Jaeger~\cite{jaeger}. Appendix~\ref{app:metric-collec} lists the collected metrics and their data sources.
Each run includes 90s of warm-up and 90s of measurement, and is stored as one JSON file.

\para{Intervention scenarios.}
We consider three intervention targets motivated by common operational needs in microservice systems: (1) \textbf{replica count}, to evaluate scaling decisions and identify capacity bottlenecks; (2) \textbf{latency}, to assess how local latency improvements affect end-to-end latency; and (3) \textbf{CPU usage}, to assess how resource constraints affect end-to-end latency.
Since performance problems may be localized to specific instances, we apply latency interventions to an entire service, a single instance, or a subset of instances.

\para{Intervention injectors.}
Each injector changes exactly one variable of a run and leaves other settings unchanged.
For replica count, the injector scales the deployment of the target service from $n$ to $n+k$ replicas.
For CPU usage, the injector lowers the CPU limit of the target service or of a single instance, which caps its CPU usage, and verifies the applied resources.
For latency, we add a delay hook to the server-side request handlers of each service.

\para{Ground-truth collection.}
We collect ground truth in two steps. Appendix~\ref{app:bench-collection} provides the notation and detailed procedures for collecting baseline runs and intervention pairs.

\textit{Step 1: Baseline runs.}
Given an environment configuration, we enumerate configurations that assign each service a CPU request and a replica count from predefined sets while keeping the total requested CPU below the capacity budget.
We run each configuration under multiple load levels, where the total target RPS scales with the replica counts.
We then compute the latency ratio $\rho(r)$ of each run relative to the same configuration at its lowest load and classify runs into four regimes.
We divide runs into regimes because some intervention effects appear only under certain loads. For example, adding replicas reduces latency only near a bottleneck, while the effect of an injected delay is clearest under light load.

\textit{Step 2: Intervention runs.}
For each baseline run and service, we select interventions according to the regime of the run.
For CPU usage, we apply CPU limits between the CPU request and the measured CPU usage of the service, and every two limits form a pair. This induces resource constraints in an initially healthy system.
For replica count, we scale out the service as long as the total requested CPU stays within the capacity budget. This tests whether an estimator distinguishes scaling actions that relieve a bottleneck from those that provide little benefit.
For latency, we inject delays of increasing size into the service and pair each delay with the next smaller delay or with no delay.

\subsection{Intervention Query Generator}
\label{sec:bench:query}

DorBench converts collected runs into evaluation queries using an intervention query generator. Its inputs are a causal graph, an intervention pair, deployment knobs (e.g., replica counts and CPU requests), and runtime metrics available for conditioning (e.g., CPU usage, self latency, and RPC latency). The generator produces queries in three steps.
First, because every run is recorded as a JSON file, it compares the two runs of the pair to find which node was intervened on and its new value.
Second, the workload and every knob must be either intervened on or conditioned on.
Third, descendants of the intervened nodes cannot be conditioned on, because their values must be inferred by propagating the intervention through the graph.
As a result, a query either conditions only on the workload and the knobs that are not intervened on, or additionally conditions on observed runtime metrics that are not descendants of the intervention.
Each query records known values in \texttt{conditions}, intervention targets and their assigned values in \texttt{interventions}, and target latency metrics in \texttt{inference}. Users can also formulate queries in this format.
The latencies measured before and after the intervention is the ground truth for evaluating the outcomes.
Table~\ref{tab:benchmark-stats} summarizes the generated evaluation queries in our paper.

\suppressfloats[t]
\begin{figure}[t]
    \centering
    \includegraphics[width=\columnwidth]{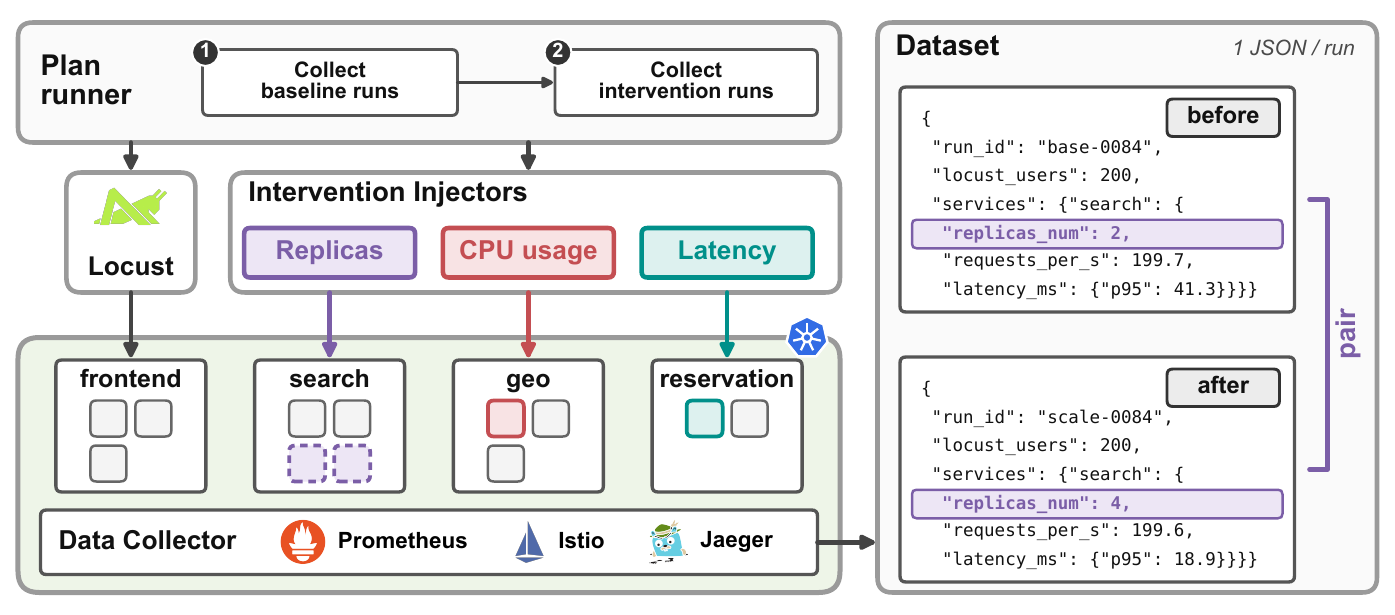}
    \caption{Architecture of DorBench. The plan runner first collects baseline runs and then intervention runs. Each run is stored as one JSON file, and a run before and after an intervention forms a pair.}
    \label{fig:bench-arch}
\end{figure}

\section{Evaluation}
\label{sec:evaluation}

We evaluate \sysname on representative microservice applications, against state-of-the-art correlational and causal baselines. Major results include: \textbf{(1)} \sysname transfers from staging to production without retraining, achieving P95 latency prediction MAEs of 6.14~ms and 4.05~ms on Hotel Reservation and Social Network, respectively. This represents error reductions up to 53.2\% and 28.1\%, over correlational and causal baselines, respectively. \textbf{(2)} \sysname achieves the lowest intervention-effect prediction error across a diverse set of intervention categories. In categories such as CPU-usage and self-latency interventions, \sysname even reduce the prediction error by up to 87.0\% and 98.2\%, respectively.

\subsection{Experimental Setup}
\label{sec:evaluation:setup}

\para{System setup.} We evaluate \sysname on Hotel Reservation and Social Network from DeathStarBench~\cite{deathstarbench}, deployed on CloudLab with Kubernetes 1.36.6. Our staging and production-scale testbeds contain 5 and 55 servers (200 and 2,200 vCPUs), respectively. Each server has 192~GB of RAM and a 10~Gbps network interface. For each application, we train \sysname and all baselines only on staging data. Then we use the trained models in the {\bf production environment} without additional retraining.

\para{Deployment.} We generate requests using Locust~\cite{locust}, with the request mixes detailed in Appendix~\ref{app:workload-details}. Hotel Reservation workloads range from 100--10,500 users in staging and 4,800--59,400 users in production. Social Network workloads range from 100--6,000 concurrent users in staging and 1,600--28,800 in production. In Hotel Reservation, each service has 1–8 replicas in staging and 48–128 replicas in production. In Social Network, each service has 1–4 replicas in staging and 16 replicas in production. Following the procedure in \S\ref{sec:bench:design}, we collect 30,038 experimental runs. Table~\ref{tab:benchmark-stats} summarizes the number of test queries by category across both environments.

\para{Metrics.} All models predict P95 end-to-end latency. For normal and heavy workloads, we report the mean absolute error~(MAE) between predicted and measured P95 latencies. For intervention queries, we report average treatment effect~(ATE) prediction error, defined as the MAE between predicted and measured changes in P95 latency. Error bars represent 95\% confidence intervals computed from the standard error of the mean (SEM) within each evaluation category.

\para{Baselines.} We compare \sysname against the following baselines. A  superscript $^*$ denotes adaptations to support our intervention queries. (1)~\textbf{MLP} uses a residual multilayer perceptron to directly predict application latency from workload, service configuration, and query-specific inputs. (2)~\textbf{GRAF and GRAF$^*$}~\cite{graf} use graph neural networks with directed message passing on the application's service call graph. (3)~\textbf{SAGE$^*$}~\cite{gan2021sage} combines a causal Bayesian network with variational autoencoders to model service performance. (4)~\textbf{CausIL and CausIL$^*$}~\cite{chakraborty2023causil} use polynomial structural causal models, providing comparisons to \sysname's causal graph and mechanism design. Adaptation details appear in Appendix~\ref{app:baseline-adaptations}.

\begin{table}[!t]
    \centering
    \fontsize{8.5pt}{10pt}\selectfont
    \setlength{\tabcolsep}{2.5pt}
    \renewcommand{\arraystretch}{0.95}
    \setlength{\aboverulesep}{0.8pt}
    \setlength{\belowrulesep}{0.8pt}
    \begin{tabular}{@{}lrrrrr@{}}
        \toprule
        & \multicolumn{2}{c}{Staging}
        & \multicolumn{2}{c}{Production}
        & \\
        \cmidrule(lr){2-3}
        \cmidrule(lr){4-5}
        Category & HR & SN & HR & SN & Total \\
        \midrule

        \multicolumn{6}{@{}l}{\textit{Runs by workload category}} \\
        Observational
            & 6,395 & 3,152 & 527 & 120 & 10,194 \\
        Heavy workload
            & 9,906 & 4,281 & -- & -- & 14,187 \\

        \midrule
        \multicolumn{6}{@{}l}{\textit{Intervention pairs}} \\
        Replica count
            & 1,977 & 973 & 110 & 72 & 3,132 \\
        Self latency
            & 2,986 & 1,880 & 185 & 78 & 5,129 \\
        CPU usage
            & 1,158 & 496 & 100 & 46 & 1,800 \\
        Total pairs
            & 6,121 & 3,349 & 395 & 196 & \textbf{10,061} \\

        \bottomrule
    \end{tabular}
    \caption{Evaluation queries generated by DorBench.
    HR: Hotel Reservation; SN: Social Network.}
    \label{tab:benchmark-stats}
\end{table}

\subsection{Prediction Accuracy in Production}
\label{sec:eval-production}

We evaluate if local mechanisms learned in staging can predict latency and intervention effects at a larger deployment scale.

\subsubsection{Latency prediction}
\label{sec:eval-production-latency}

\begin{figure}[t]
    \centering
    \includegraphics[width=0.95\columnwidth]{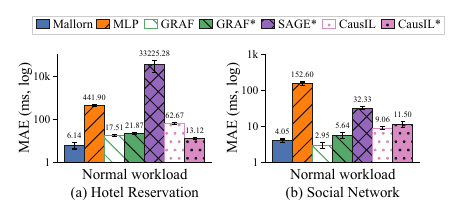}
    \caption{P95 latency prediction error in production.}
    \label{fig:production-workload-p95}
\end{figure}

\sysname achieves high latency prediction accuracy across both applications in production. As Figure~\ref{fig:production-workload-p95} shows, for Hotel Reservation, \sysname achieves a P95 MAE of $6.14 \pm 1.98$\,ms, reducing MAE by 53.2\%--99.98\% across all baselines. For Social Network, \sysname achieves a P95 MAE of $4.05 \pm 0.42$\,ms, reducing MAE by 28.1\%--97.3\% relative to most of the baselines. With the adapted evaluation strategy that brings inputs closer to its training range, GRAF achieves a slightly lower P95 MAE of $2.95 \pm 0.53$\,ms in Social Network, but the difference from \sysname{} remains small.

\sysname also captures latency trends across production workloads. Figure~\ref{fig:production-varying-workload} shows that, across runs with matched replica counts, \sysname closely follows the measured P95 latency as the request rate per frontend instance increases. In contrast, MLP and SAGE$^*$ (not shown) substantially overestimate latency on the same runs.

\begin{figure}[t]
    \centering
    \includegraphics[width=0.9\columnwidth]{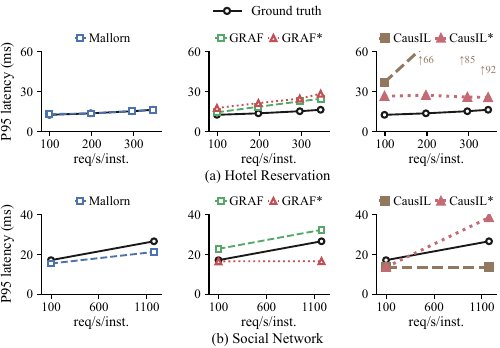}
    \caption{P95 predictions in production with matched replicas.}
    \label{fig:production-varying-workload}
\end{figure}

\begin{figure}[t]
    \centering
    \includegraphics[width=\columnwidth]{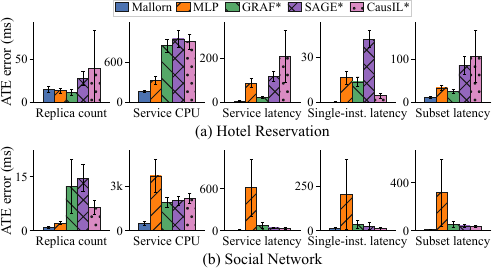}
    \caption{P95 latency intervention-effect prediction error in production across conditioning settings.}
    \label{fig:prod-intervene}
\end{figure}

\subsubsection{Intervention prediction}
\label{sec:eval-production-interventions}
Figure~\ref{fig:prod-intervene} compares P95 latency intervention-effect prediction errors across intervention categories in production. For Hotel Reservation, \sysname achieves ATE prediction errors of $163.55 \pm 19.24$\,ms for CPU-usage interventions and $6.39 \pm 1.88$\,ms for service self-latency interventions, reducing errors by 49.3\%--82.7\% and 70.1\%--96.9\%, respectively. For single-instance and instance-subset self-latency interventions, its errors are $0.29 \pm 0.10$\,ms and $12.14 \pm 2.12$\,ms, reducing errors by 93.4\%--99.3\% and 52.1\%--88.7\%, respectively. For replica-count interventions, \sysname has an error of $15.27 \pm 3.48$\,ms, reducing errors by 45.1\%--60.9\% relative to SAGE$^*$ and CausIL$^*$. GRAF$^*$ and MLP have lower point estimates of $11.77 \pm 3.66$\,ms and $13.50 \pm 2.51$\,ms, respectively.

For Social Network, \sysname achieves a replica-count ATE prediction error of $0.97 \pm 0.17$\,ms, reducing errors by 55.6\%--93.4\%. For CPU-usage and service self-latency interventions, its errors are $479.24 \pm 146.37$\,ms and $11.35 \pm 5.42$\,ms, reducing errors by 74.8\%--87.0\% and 66.4\%--98.2\%, respectively. For single-instance self-latency interventions, its error is $11.61 \pm 7.37$\,ms, reducing errors by 0.1\%--94.3\%. CausIL$^*$ has a comparable error of $11.62 \pm 7.29$\,ms. For instance-subset self-latency interventions, its error is $10.07 \pm 4.17$\,ms, reducing errors by 72.7\%--96.8\%.

\begin{figure}[!t]
    \centering
    \includegraphics[width=\columnwidth]{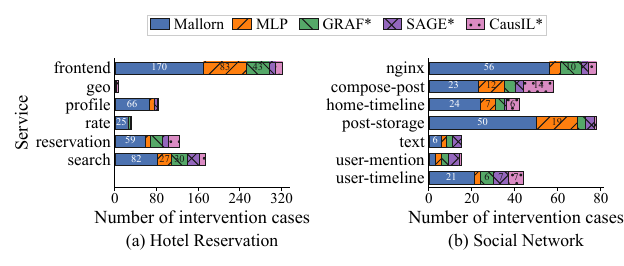}
    \caption{Intervention-effect prediction wins by service in production. A win denotes the lowest ATE prediction error among five models.}
    \label{fig:production-service-win-counts}
\end{figure}

\begin{figure}[!t]
    \centering
    \includegraphics[width=\columnwidth]{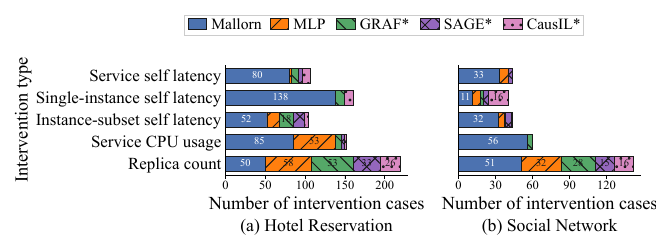}
    \caption{Intervention-effect prediction wins by intervention type in production. A win denotes the lowest ATE prediction error among five models.}
    \label{fig:production-intervention-type-win-counts}
\end{figure}

To further examine whether these gains extend across services, we compare intervention-effect prediction wins. Figure~\ref{fig:production-service-win-counts} shows \sysname has better performance on services with heavier workloads, such as frontend, nginx, and post-storage. For lightweight services, where performance modeling shows smaller differences, their prediction accuracy is similar and \sysname performs comparably. On the other hand, grouping queries by intervention type in Figure~\ref{fig:production-intervention-type-win-counts}  reveals that \sysname performs particularly well on service CPU usage, as these interventions induce complex dependencies to propagate their effects. Our fine-grained model captures these well. In contrast, latency effects propagate primarily additively, and replica-count scaling follows simpler patterns that baselines can easily learn. This results in more evenly distributed wins across models in those categories.

\subsubsection{Staging-to-production transfer}
\label{sec:eval-production-comparison}

To better understand \sysname's transferability across deployment scales, we first examine instance-level workloads in staging and production. Although production reaches approximately 5.6$\times$ the maximum concurrent user count in the staging training data, the average request rate per instance remains within the staging training range in both applications. This overlap motivates reusing local mechanisms learned in staging across larger deployments.

Comparable local inputs, however, do not imply identical performance across environments. In Figure~\ref{fig:matched-staging-production-ratios} (Appendix~\ref{app:matched-staging-production}), for each service, we compute the ratios of average measured per-instance CPU usage and measured service P95 latency in production to their corresponding values in staging. In Hotel Reservation, per-service median ratios range from 1.01 to 1.07 for CPU usage and from 0.99 to 1.03 for P95 latency. Social Network shows greater variation in service P95 latency, with median ratios ranging from 0.71 to 1.64.

Using the frontend runs from the comparison above, we evaluate \sysname's P95 end-to-end latency prediction accuracy in production. Despite the measured differences across environments, \sysname achieves MAEs of 7.75ms and 4.07ms for Hotel Reservation and Social Network, respectively. These results demonstrate \sysname's ability to predict application performance across deployment scales without retraining, demonstrating its design of composing reusable local causal mechanisms learned in staging.

\subsection{Prediction Accuracy in Staging}
\label{sec:eval-staging}

We next evaluate \sysname in staging to establish a reference accuracy without environment changes.

\subsubsection{Latency prediction}
To assess causal modeling independently of cross-environment transfer, we train and test all models in staging. Under normal and heavy workloads, \sysname achieves P95 MAEs of $9.62 \pm 5.22$\,ms and $121.15 \pm 16.19$\,ms for Hotel Reservation, and $6.43 \pm 2.61$\,ms and $63.52 \pm 9.46$\,ms for Social Network. For Hotel Reservation, compared with MLP, GRAF, GRAF$^*$, and CausIL$^*$, \sysname reduces MAE by 40.1\%--64.7\% under normal workloads and 8.1\%--55.1\% under heavy workloads. SAGE$^*$ achieves lower point estimates in both Hotel Reservation regimes. For Social Network, \sysname reduces MAE by 33.2\%--81.4\% under normal workloads and 8.3\%--71.6\% under heavy workloads across all baselines. \sysname{} also consistently captures workload-induced latency changes across both applications in staging. As request rates per frontend instance increase, \sysname closely follows the increase in latency variability. Figures~\ref{fig:staging-workload-p95} and~\ref{fig:varying-workload} in Appendix~\ref{app:staging-latency-prediction} provide  detailed baseline comparisons and workload-response plots.

\subsubsection{Intervention prediction}
In Figure~\ref{fig:staging-intervene}, \sysname achieves the lowest ATE prediction error in every evaluated category. For CPU-usage interventions, \sysname achieves ATE prediction errors of $139.79 \pm 19.84$\,ms and $479.13 \pm 70.07$\,ms for Hotel Reservation and Social Network, reducing errors by 53.8\%--86.6\% and 51.3\%--75.6\%, respectively. For service self-latency interventions, its errors are $5.18 \pm 0.64$\,ms and $3.60 \pm 0.72$\,ms, reducing errors by 75.6\%--96.6\% and 77.0\%--91.7\%, respectively. For replica-count interventions, \sysname achieves ATE prediction errors of $26.48 \pm 3.83$\,ms and $38.15 \pm 7.58$\,ms for Hotel Reservation and Social Network, reducing errors by 5.4\%--47.5\% and 13.3\%--39.9\%, respectively. For single-instance self-latency interventions, its errors are $20.63 \pm 1.69$\,ms and $5.67 \pm 1.33$\,ms, reducing errors by 5.9\%--58.9\% and 75.9\%--86.6\%, respectively. For instance-subset self-latency interventions in Social Network, \sysname achieves an error of $3.11 \pm 0.61$\,ms, reducing errors by 89.2\%--93.2\%.

Similar to the production results, prediction accuracy across intervention types reflects their underlying performance dependencies. Another factor contributing to \sysname's advantage in CPU-usage interventions is its ability to handle input values outside their training ranges, particularly for queries with additional conditioning variables. Specifically, \sysname reduces the ATE prediction error relative to MLP by 64.6\%--69.6\% for queries with at least one input outside its training range, compared with 45.8\%--56.3\% for queries with all inputs within their training ranges.

\begin{figure}[!t]
    \centering
    \includegraphics[width=\columnwidth]{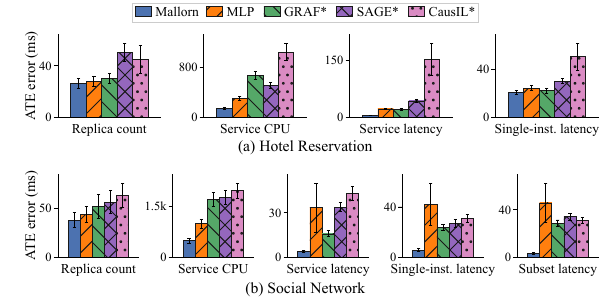}
    \caption{P95 latency intervention-effect prediction error in staging cross conditioning settings.}
    \label{fig:staging-intervene}
\end{figure}

\subsubsection{Analysis of prediction accuracy}
\label{sec:eval-staging-analysis}

\begin{figure}[t]
    \centering
    \includegraphics[width=0.8\columnwidth]{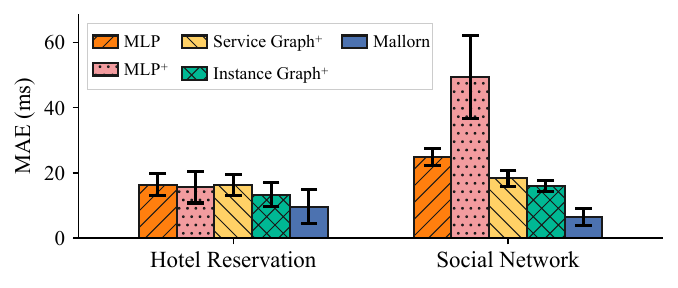}
    \caption{P95 latency prediction error under normal staging workloads, comparing auxiliary supervision and graph representations. Superscript $+$ denotes auxiliary supervision.}
    \label{fig:mlp-comparison}
\end{figure}

\para{Model design.} To further understand the advantages of causal modeling over the baselines in staging, we compare the baseline MLP and our  \sysname under normal workloads, where queries involve no extending conditioning variables and most inputs fall within their training ranges. To isolate the contributions of different model designs, we compare MLP with three variants (Figure~\ref{fig:mlp-comparison}). MLP$^{+}$ introduces auxiliary supervision of latency metrics during training. Service Graph$^{+}$ and Instance Graph$^{+}$ extend MLP$^{+}$ by organizing MLP modules according to service-level and instance-level dependency graphs, and propagating learned representations along these dependencies. In Social Network, MLP$^{+}$ shows high sensitivity to replica configurations, however, graph-based designs improve prediction accuracy by constraining interactions among learned representations according to system dependencies, rather than requiring the model to learn dependencies entirely from data. Instance Graph$^{+}$ reduces P95 MAE relative to MLP by 19.2\% for Hotel Reservation and 35.9\% for Social Network. These results support \sysname's compositional design, which decomposes complex performance relationships into local mechanisms and combines them according to explicit system dependencies. Auxiliary supervision encourages the model to learn intermediate system states, but does not explicitly specify how these states interact to determine application latency. Its benefits therefore depend on how the model incorporates this supervision into end-to-end prediction.

Beyond the benefits of explicit dependency modeling, \sysname differs from other graph-based baselines in how it models and propagates performance effects. GRAF learns interactions among services through message passing, whereas \sysname explicitly models how changes in individual system variables propagate through causal dependencies. CausIL models causal mechanisms using polynomial regression and aggregates instance-level latency statistics. In contrast, \sysname models nonlinear performance relationships among observable and latent variables and propagates latency distributions rather than summary statistics, preserving information needed to predict tail latency.

\para{Intermediate states.} \sysname predicts intermediate CPU usage and instance P95 latency from workload and resource configurations and propagates their effects to application latency. Figure~\ref{fig:intermediate-actual-vs-mallorn} (Appendix~\ref{app:intermediate-state-prediction}) compares these predictions with staging measurements. Across services, predicted average CPU usage is within 3.7\% and 11.2\% of the measured values for Hotel Reservation and Social Network, respectively. Predicted instance P95 latency is within 18.53\,ms and 23.51\,ms of the measured values, with relative deviations within 17.0\% and 44.0\%, respectively. These results indicate that \sysname captures intermediate resource usage and instance latency. SAGE$^*$ requires measured resource metrics as inputs, which may not be available under hypothetical system changes. Even when provided with the same measured resource metrics, \sysname achieves lower prediction errors than SAGE$^*$, suggesting that its finer-grained causal dependencies better capture the relationship between resource states and application latency.

\subsection{Microbenchmark}

\para{Instance-level variability.} To understand the degree of instance-level heterogeneity that \sysname accommodate in the evaluation, we examine instance request rate and CPU usage, both of which are key factors affecting latency. Among all examined services, Hotel Reservation's search service and Social Network's post-storage service show the largest observed differences across instances. For the search service, the maximum-to-minimum ratios across pods are $1.25\times$ for request rate and $1.60\times$ for CPU usage; the corresponding ratios for the post-storage service are $1.30\times$ and $1.38\times$.

\para{Sensitivity to latent dimension.} The latent dimension $d$ is the number of learned features in \sysname's hidden representation. We vary the latent dimension $d \in \{1,2,4,8,16\}$ while keeping the remaining settings unchanged, and evaluate both applications in staging. Figure~\ref{fig:latent-dimension-sensitivity} (Appendix~\ref{app:latent-dimension-sensitivity}) shows P95 prediction MAEs across all categories. The results show that CPU-usage interventions are more sensitive to latent dimension in both applications, but increasing the dimension does not consistently improve overall prediction accuracy.

\para{Nonlinear mechanisms.} To assess the contribution of nonlinear causal mechanisms, we replace \sysname with linear models while preserving the causal graph and all other settings. Linear mechanisms increase prediction errors across nearly all query categories, with errors reaching up to $6.65\times$. Even for replica-count interventions, whose effects may appear approximately linear over a limited workload range, linear mechanisms increase prediction errors by up to $3.2\times$. These results highlight the importance of modeling nonlinear relationships in addition to capturing causal dependencies.

\par
\endgroup

\section{Discussion and Limitations}
\label{sec:discuss}

\para{Hardware compatibility.} \sysname assumes comparable hardware between staging and production, which is reasonable in practice: performance-testing guidelines recommend that staging match the production configuration and differ primarily in scale~\cite{eismann2020microservices,awsloadtest}. Transfer across hardware types would require extending the causal model to capture their effects on system performance.

\para{Mechanism invariance.} Model transfer relies on local causal mechanisms remaining invariant across deployment scales. Changes to service implementations, runtime environments, or RPC protocols may alter these mechanisms, requiring additional staging experiments and retraining of the affected model components before deployment.

\section{Related Work}

\para{Data-driven performance management.}
A large body of work has examined performance variability in
microservices caused by workload fluctuations, resource contention,
and complex service dependencies.
To mitigate such variability, several approaches dynamically scale
replicas using analytical performance models
\cite{gias2019atom}\cite{luo2023erms},
learning-based techniques
\cite{sachidananda2024erlang}\cite{rzadca2020autopilot},
or feedback control \cite{baarzi2021showar}.
Fluxion~\cite{liang2023fluxion} employs modular learning to predict
end-to-end latency under deployment changes, while
Parslo~\cite{mirhosseini2021parslo} decomposes application-level SLOs
into service-level latency budgets to inform scaling decisions.
Other approaches focus on vertical resource allocation.
Seer~\cite{gan2019seer} leverages convolutional and recurrent neural
networks to anticipate QoS violations and advise corrective resource
allocation, while FIRM~\cite{qiu2020firm} and Autothrottle~\cite{autothrottle} leverage reinforcement learning to diagnose performance issues
and dynamically reprovision resources.
Sinan~\cite{zhang2021sinan} and GRAF~\cite{graf} leverage
deep neural networks to learn the relationship between resource
allocation and application performance, while
Cilantro~\cite{bhardwaj2023cilantro} learns resource-to-performance
mappings through online feedback.

\vspace{0.5em}

\para{Causality-driven performance analysis.}
Causal modeling has been widely adopted in performance debugging,
root cause analysis, and fault localization.
Sage~\cite{gan2021sage} employs causal Bayesian networks and
graphical variational autoencoders to reason about performance
degradation, while CauseInfer~\cite{chen2014causeinfer} constructs
hierarchical causal graphs to identify performance bottlenecks.
CIRCA~\cite{li2022circa} and RCD~\cite{ikram2022rcd} leverage
intervention recognition and localized causal discovery,
respectively, to identify root causes.
Cloud Atlas~\cite{xie2024cloudatlas} employs large language models
and system domain knowledge to construct causal graphs for fault
localization.
CORAL~\cite{wang2023coral} and RUN~\cite{lin2024run} leverage
incremental causal graph learning and neural Granger causality,
respectively, for root cause analysis.
LatentScope~\cite{xie2024latentscope} models the unobserved states
of system components as latent variables and leverages anomalies
in associated monitoring metrics to identify root causes.

In addition, causal concepts have been explored for performance
modeling. For example, CausIL~\cite{chakraborty2023causil} learns
instance-level causal dependencies under dynamic microservice
deployments, while CausalSim~\cite{alomar2023causalsim} learns
causal models of latent factors to mitigate biases in trace-driven
simulations.
LatenSeer~\cite{zhang2023latenseer} constructs dependency trees
from distributed traces to model how latency changes propagate
through sequential and parallel service invocations.
The Mystery Machine~\cite{chow2014mystery} infers causal
dependencies from execution logs and analyzes slack to estimate
the latency benefits of component optimizations.
Coz~\cite{curtsinger2015coz} introduces virtual speedups by
pausing concurrent threads to estimate the performance gains
of code optimizations, while Slowpoke~\cite{xie2026slowpoke}
extends causal profiling to microservices by selectively slowing
down non-target services to estimate throughput.

\section{Conclusion}

\sysname is a scale-invariant causal framework
that predicts end-to-end microservice latency
under hypothetical system interventions.
\sysname learns local, instance-level causal mechanisms and
composes them according to system dynamics
to estimate service-level and application-level metrics.
When trained in small-scale staging environments,
\sysname transfers directly to production
without retraining and substantially improves
latency prediction accuracy over both
correlational and causal baselines.

\newpage

\bibliographystyle{plain}
\bibliography{references}

\clearpage
\appendix
\raggedbottom
\raggedend

\section*{Appendices}

\section{Application workload details}
\label{app:workload-details}

Locust~\cite{locust} generates requests using the following mix for each application.

\noindent\begin{minipage}[t]{0.48\columnwidth}
\vspace{0pt}
\textbf{Hotel Reservation:}
\begin{itemize}[leftmargin=*, noitemsep, topsep=2pt]
    \item Search: 60\%
    \item Recommendation: 25\%
    \item Reservation: 5\%
    \item Login: 10\%
\end{itemize}
\end{minipage}\hfill
\begin{minipage}[t]{0.48\columnwidth}
\vspace{0pt}
\textbf{Social Network:}
\begin{itemize}[leftmargin=*, noitemsep, topsep=2pt]
    \item Post creation: 20\%
    \item Home timeline: 65\%
    \item User timeline: 15\%
\end{itemize}
\end{minipage}

\section{Benchmark Collection Details}
\label{app:bench-collection}

We detail the ground-truth collection procedures used by DorBench.
Table~\ref{tab:bench-notation} defines the notation;
Algorithms~\ref{alg:collect-observation} and~\ref{alg:collect-intervention}
specify how we collect baseline runs and intervention pairs, respectively.

\begin{table}[H]
    \centering
    \small
    \setlength{\tabcolsep}{3pt}
    \renewcommand{\arraystretch}{1.0}
    \begin{tabularx}{\columnwidth}{@{}lX@{}}
        \toprule
        Symbol & Description \\
        \midrule
        $s$ & A service; $s\in S$ \\
        $c$ & A configuration; $c\in C$ \\
        $r$ & A run; $r\in R$ \\
        $n_s$, $q_s$ & Replicas, CPU request of $s$ \\
        $n_{\mathrm{fe}}$ & Replicas of the frontend \\
        $\lambda$ & Target RPS per replica; $\lambda\in\Lambda$ \\
        $u$ & Total target RPS \\
        $\mathrm{cpu}(r,s)$ & Measured CPU of $s$ in $r$ \\
        $\delta$ & Delay injected into a service \\
        \midrule
        $S$ & Set of services \\
        $Q_E$, $N_E$ & Predefined sets of CPU requests, replica counts \\
        $K_E$ & Upper bound on total requested CPU \\
        $\Lambda$ & Predefined set of target RPS per replica \\
        $E$ & Environment configuration \\
        \midrule
        $L(r)$ & Frontend mean latency of $r$ \\
        $L_0(c)$ & Latency of $c$ at its lowest load \\
        $\rho(r)$ & Latency ratio $L(r)/L_0(c)$ \\
        $\mathrm{regime}(r)$ & Operating regime of $r$ given $\rho(r)$ \\
        \midrule
        $\mathrm{CandLimits}(\mathrm{cpu}(r,s))$ & Candidate CPU limits \\
        $\mathrm{Target}(S)$ & Services eligible for replica interventions \\
        $\mathrm{Step}(n_s)$ & Candidate replica counts when scaling out from $n_s$ \\
        $\mathrm{CandDelays}(s)$ & Candidate delays to inject into $s$ \\
        $\mathrm{Base}(\delta)$ & Lower delay paired with $\delta$ \\
        \bottomrule
    \end{tabularx}
    \caption{Notation for Algorithms~\ref{alg:collect-observation} and~\ref{alg:collect-intervention}.}
    \label{tab:bench-notation}
\end{table}

\medskip
\noindent\begin{minipage}{\columnwidth}
\csname @twocolumnfalse\endcsname
\begin{algorithm}[H]
\small
\SetAlCapFnt{\small}\SetAlCapNameFnt{\small}
\SetKw{Run}{run}
\SetKwInput{KwIn}{Input}
\SetKwInput{KwOut}{Output}
\caption{\textsc{Collect\_Baseline}$(E)$}
\label{alg:collect-observation}
\KwIn{$S$, $Q_E$, $N_E$, $K_E$, $\Lambda$}
\KwOut{$R$; $\rho(r)$ and regime$(r)$ for all $r\in R$}
$C\gets\{c\in(Q_E\times N_E)^S:\ \sum_s n_s(q_s+10\,\mathrm{m})<K_E\}$\;
$R\gets\big\{\big(c,\ \lambda\cdot\min(n_{\mathrm{fe}},\ \tfrac{1}{|S|}\textstyle\sum_s n_s)\big):\ c\in C,\ \lambda\in\Lambda\big\}$\;
\Run every $r\in R$ and measure $L(r)$\;
\ForEach{$c\in C$}{
  $u_0\gets\min\limits_{(c,u)\in R} u$\;
  $L_0(c)\gets L(c,\ u_0)$\;
}
\ForEach{$r=(c,u)\in R$}{
  $\rho(r)\gets L(r)/L_0(c)$\;
  \lIf{$\rho(r)<1.5$}{regime$(r)\gets$ normal}
  \lElseIf{$1.5\le\rho(r)<4$}{regime$(r)\gets$ knee}
  \lElseIf{$4\le\rho(r)<8$}{regime$(r)\gets$ near-saturation}
  \lElseIf{$\rho(r)\ge8$}{regime$(r)\gets$ saturation}
}
\end{algorithm}

\end{minipage}\par

\medskip
\noindent\begin{minipage}{\columnwidth}
\csname @twocolumnfalse\endcsname
\begin{algorithm}[H]
\small
\SetAlCapFnt{\small}\SetAlCapNameFnt{\small}
\SetKw{Run}{run}
\SetKw{Pair}{pair}
\SetKwComment{Cm}{$\triangleright$ }{}
\caption{\textsc{Collect\_Intervention}$(R)$}
\label{alg:collect-intervention}
\ForEach{$r\in R$, $s\in S$}{
  \Cm{CPU usage}
  \If{$\rho(r)<3$}{
    $D\gets\{\ell\in\mathrm{CandLimits}(\mathrm{cpu}(r,s)):\ q_s\le\ell<\mathrm{cpu}(r,s)\}$\;
    \If{$|D|\ge2$}{
      \lForEach{$\ell\in D$}{\Run $r_\ell\gets r$ with limit $\ell$ on $s$}
      \lForEach{$\ell_i>\ell_j\in D$}{\Pair $(r_{\ell_i}\to r_{\ell_j})$}
    }
  }
  \Cm{replicas}
  \If{$1.5\le\rho(r)\le8$ and $s\in\mathrm{Target}(S)$}{
    \ForEach{$n'\in\mathrm{Step}(n_s)$}{
      $r'\gets r$ with $n_s\gets n'$\;
      \lIf{$\sum_{t\in S} n_t(q_t+10\,\mathrm{m})<K_E$ in $r'$}{\Run $r'$; \Pair $(r\to r')$}
    }
  }
  \Cm{delay}
  \If{$\rho(r)<1.5$}{
    $\Delta_s\gets\mathrm{CandDelays}(s)$\;
    scope $\gets$ one Pod $|$ half of the Pods $|$ all Pods of $s$\;
    \lForEach{$\delta\in\Delta_s\cup\mathrm{Base}(\Delta_s)$}{\Run $r_\delta\gets r$ with delay $\delta$ on scope}
    \lForEach{$\delta\in\Delta_s$}{\Pair $(r_\delta\to r_{\mathrm{Base}(\delta)})$}
  }
}
\end{algorithm}

\end{minipage}\par

\noindent\begin{minipage}{\columnwidth}
\section{Metrics and Data Sources}
\label{app:metric-collec}

Table~\ref{tab:scm-training-metrics} lists all the metrics
and data sources used in the implementation. The collected dataset occupies 3.76~TB of disk space.

\begin{table}[H]
    \centering
    \small
    \setlength{\tabcolsep}{3pt}
    \renewcommand{\arraystretch}{1.0}
    \renewcommand{\tabularxcolumn}[1]{m{#1}}

    \begin{tabularx}{\columnwidth}{
        @{}>{\raggedright\arraybackslash}m{0.25\columnwidth}
        >{\small\raggedright\arraybackslash}X@{}
    }
        \toprule
        \textbf{Type} & \small\textbf{Metrics and Data Sources} \\
        \midrule

        Workload &
        Locust CLI \texttt{-u} \\
        \midrule

        Replica count &
        \nolinkurl{PodList.items} \\
        \midrule

        Resource configuration &
        \nolinkurl{Pod.spec.containers[].resources.requests.cpu},
        \nolinkurl{Pod.spec.containers[].resources.requests.memory},
        \nolinkurl{Pod.spec.containers[].resources.limits.memory} \\
        \midrule

        CPU &
        \nolinkurl{container_cpu_usage_seconds_total},
        \nolinkurl{container_cpu_user_seconds_total},
        \nolinkurl{container_cpu_system_seconds_total},
        \nolinkurl{container_pressure_cpu_waiting_seconds_total},
        \nolinkurl{container_pressure_cpu_stalled_seconds_total} \\
        \midrule

        Memory &
        \nolinkurl{container_memory_working_set_bytes},
        \nolinkurl{container_memory_usage_bytes},
        \nolinkurl{container_memory_rss},
        \nolinkurl{container_memory_cache},
        \nolinkurl{container_memory_failures_total} \\
        \midrule

        Network &
        \nolinkurl{container_network_receive_bytes_total},
        \nolinkurl{container_network_transmit_bytes_total} \\
        \midrule

        Request-out &
        \nolinkurl{istio_requests_total},
        \nolinkurl{istio_request_bytes_sum},
        \nolinkurl{istio_response_bytes_sum},
        \nolinkurl{istio_tcp_sent_bytes_total},
        \nolinkurl{istio_tcp_received_bytes_total},
        \nolinkurl{data[].spans[]} \\
        \midrule

        Self latency &
        \nolinkurl{data[].spans[].duration},
        \nolinkurl{data[].spans[].startTime} \\
        \midrule

        RPC overhead &
        \nolinkurl{data[].spans[].duration} \\
        \midrule

        RPC client latency &
        \nolinkurl{data[].spans[].duration} \\
        \midrule

        Instance server latency &
        \nolinkurl{data[].spans[].duration} \\
        \midrule

        Service latency &
        \nolinkurl{data[].spans[].duration} \\
        \bottomrule
    \end{tabularx}

    \caption{Collected metrics and data sources.}
    \label{tab:scm-training-metrics}
\end{table}
\end{minipage}\par

\newpage
\section{Baseline Adaptations}
\label{app:baseline-adaptations}

We detail the baseline adaptations used to support intervention queries and evaluation across deployment scales, complementing the model descriptions in \S\ref{sec:evaluation:setup}.

\para{MLP.} For service-wide CPU-usage and self-latency interventions, we provide the corresponding service-average values as additional inputs. For instance-level self-latency interventions, we use the per-service maximum of each latency statistic and the number of intervened instances to capture the magnitude and scope of the intervention without relying on instance identities. When additional conditions are specified, we represent each service metric by the mean of its instance measurements and the number of contributing instances, as these measurements typically vary little across instances of the same service. These summaries provide fixed-size inputs, allowing MLP trained on staging data to be evaluated under production-scale configurations.

\para{GRAF and GRAF$^*$.} We use GRAF's asymmetric latency prediction loss~\cite{graf}. Each service node receives its request rate and total CPU allocation, computed as the product of its replica count and per-replica CPU request. GRAF$^*$ extends the node features with query-specific inputs using the same representations as MLP. For production evaluation, we follow GRAF's workload-scaling strategy~\cite{graf2} to scale down each service's request rate and replica count by a factor of eight while preserving per-replica resource configurations. We select this factor based on the training ranges of service request rates and total CPU allocations, without using latency outcomes.

\para{SAGE$^*$.} For latency prediction under normal and heavy workloads, SAGE$^*$ receives measured service resource and network metrics, while latency measurements are withheld. For each service, we introduce replica count, resource configuration, self latency, and request rate as causal parents of its server-latency node and the round-trip network-delay nodes associated with its incoming and outgoing RPCs. We use the same intervention representations as MLP and GRAF$^*$.

\para{CausIL and CausIL$^*$.} We implement CausIL following its ground-truth causal graph~\cite{chakraborty2023causil}. CausIL$^*$ extends the graph with network resource states, resource configurations, and self-latency variables. Inspired by SAGE's causal Bayesian network~\cite{gan2021sage}, we consider workload variables as candidate parents of network resource states. As in CausIL, we use fGES for causal structure selection and second-degree polynomial functions to model the structural mechanisms. We introduce a workload adapter that distributes incoming workload across replicas to support workload and replica-count interventions. For interventions on other variables, we set the intervened variables to their specified values before propagating the effects through the causal graph.

\clearpage
\begingroup
\setlength{\intextsep}{0pt}
\section{Staging Latency Prediction}
\label{app:staging-latency-prediction}

\begin{figure}[H]
    \centering
    \includegraphics[width=\columnwidth]{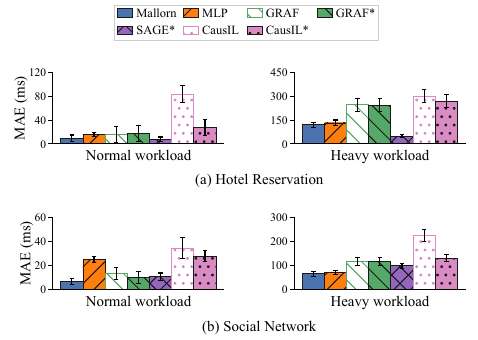}
    \caption{P95 latency prediction error in staging.}
    \label{fig:staging-workload-p95}
\end{figure}

\begin{figure}[H]
    \centering
    \includegraphics[width=\columnwidth]{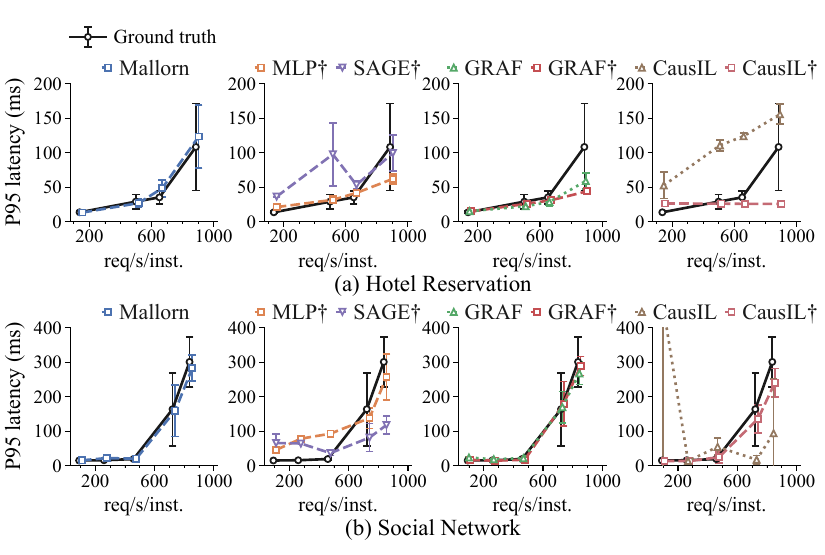}
    \caption{P95 latency under varying per-instance request rates.}
    \label{fig:varying-workload}
\end{figure}

\section{Staging-to-Production Service Comparison}
\label{app:matched-staging-production}

\begin{figure}[H]
    \centering
    \includegraphics[width=\columnwidth]{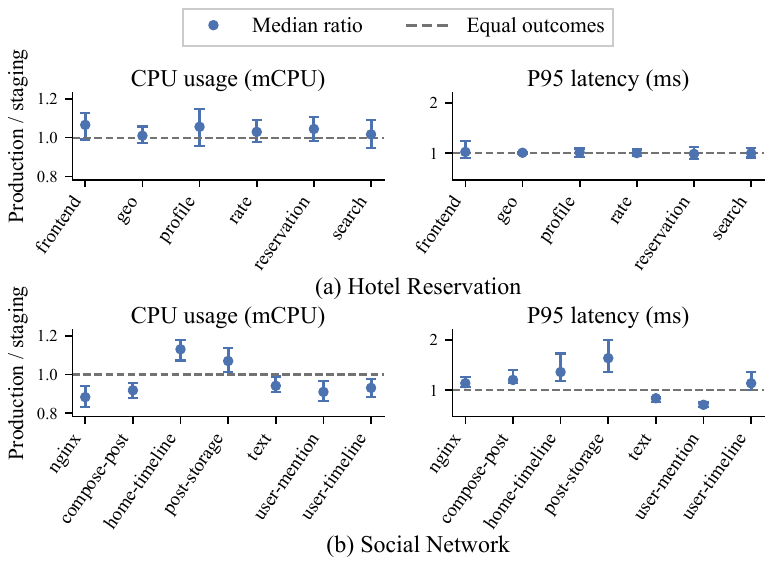}
    \caption{Production-to-staging ratios of mean per-instance CPU usage and service P95 latency under comparable local conditions. Points show medians and bars span the interquartile range; dashed lines mark equal values.}
    \label{fig:matched-staging-production-ratios}
\end{figure}

\section{Intermediate-State Prediction}
\label{app:intermediate-state-prediction}

\begin{figure}[H]
    \centering
    \includegraphics[width=\columnwidth]{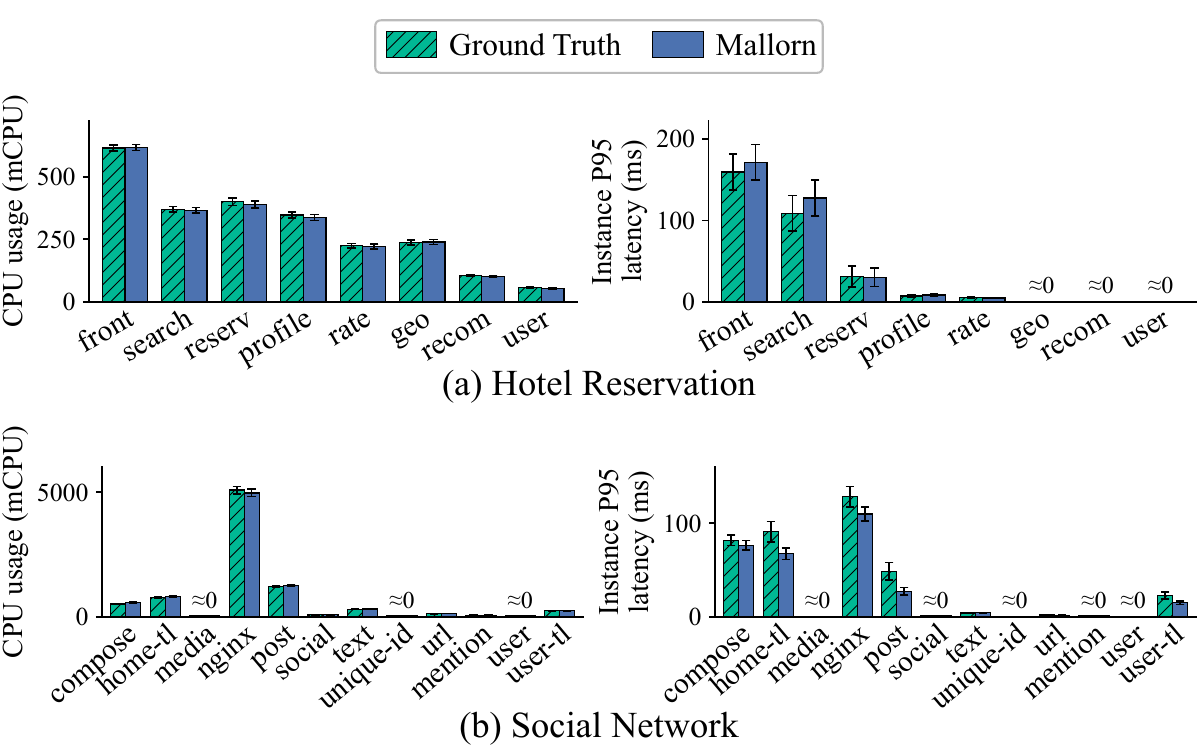}
    \caption{Measured versus predicted CPU usage and instance P95 latency in staging.}
    \label{fig:intermediate-actual-vs-mallorn}
\end{figure}

\section{Latent Dimension Sensitivity}
\label{app:latent-dimension-sensitivity}

\begin{figure}[H]
    \centering
    \includegraphics[width=0.85\columnwidth]{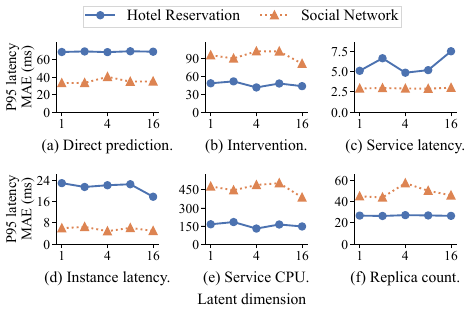}
    \caption{Sensitivity to latent dimension in staging.}
    \label{fig:latent-dimension-sensitivity}
\end{figure}
\endgroup

\end{document}